%% file: main.tex
\ifdefined\pdfoutput\pdfoutput=1\fi
\RequirePackage{fix-cm}
\documentclass[twocolumn,epjc3]{svjour3}
\smartqed
\journalname{Eur. Phys. J. C}

\usepackage{lmodern}
\usepackage{lineno}            
\usepackage{eso-pic}           
\usepackage{graphicx} 
\usepackage{xspace}
\usepackage{siunitx}
\usepackage{mathtools}
\usepackage{booktabs}
\usepackage{multirow}
\usepackage[utf8]{inputenc}
\usepackage{xcolor,colortbl}

\usepackage{amssymb} 
\usepackage{slashed}
\usepackage{changepage}   
\newcommand{\anti}{\overline}
\usepackage{tikz}
\usepackage{tikz-feynman}
\usepackage{braket}

\usepackage{tikz}
\usepackage{tikz-feynman}
\usetikzlibrary{angles, quotes}
\tikzfeynmanset{compat=1.1.0}
\renewcommand{\arraystretch}{1}
\tikzset{
  lowerarrow/.style={draw=blue, ->, thick}
}

\newcommand{\wb}{$W^\pm$ boson }
\newcommand{\wbp}{$W^\pm$ boson}

\newcommand{\RomNum}[1]{\uppercase\expandafter{\romannumeral #1\relax}}

\usepackage{makecell}

\usepackage{caption} 
\usepackage{booktabs}
\usepackage{array} 
\usepackage{placeins}
\renewcommand{\FloatBarrier}{}  
\catcode`_=12 %
\renewcommand{\texttt}[1]{%
  \begingroup
  \ttfamily
  \begingroup\lccode`~=`/\lowercase{\endgroup\def~}{/\discretionary{}{}{}}%
  \begingroup\lccode`~=`[\lowercase{\endgroup\def~}{[\discretionary{}{}{}}%
  \begingroup\lccode`~=`.\lowercase{\endgroup\def~}{.\discretionary{}{}{}}%
  \begingroup\lccode`~=`_\lowercase{\endgroup\def~}{_\discretionary{}{}{}}%
  \catcode`/=\active\catcode`[=\active\catcode`.=\active\catcode`_=\active
  \scantokens{#1\noexpand}%
  \endgroup
}
\catcode`_=8 %

\usepackage{overpic}
\usepackage{subfig}
\usepackage{caption}
\usepackage{subfig}

\newcommand{\oversbl}[5][0.45]{%
  \subfloat[\label{#3}]{\includegraphics[width=#1\textwidth]{#2}}%
}

\newcommand{\suba}{(\textbf{a}) }
\newcommand{\subb}{(\textbf{b}) }

\usepackage{textgreek}
\newcommand{\Sherpa}{\textsc{Sherpa}}
\newcommand{\Comix}{\textsc{Comix}}
\newcommand{\Hadrons}{\textsc{Hadrons++}}
\newcommand{\Pythia}{\textsc{Pythia}}
\newcommand{\MGaMC}{\textsc{MadGraph5\_\allowbreak aMC@NLO}}
\newcommand{\MGP}{\textsc{MadGraph}+\Pythia~8}
\newcommand{\MGPP}{\textsc{MG+P}}

\usepackage{listings}
\lstdefinestyle{yaml}{
     basicstyle=\color{blue}\ttfamily\footnotesize,
     rulecolor=\color{black},
     string=[s]{'}{'},
     stringstyle=\color{blue},
     comment=[l]{:},
     commentstyle=\color{black},
     morecomment=[l]{-},
     breaklines=true,
     postbreak=\mbox{\textcolor{red}{$\hookrightarrow$}\space}
 }

\usepackage[shortcuts]{extdash}

\usepackage[colorlinks=true,linkcolor=blue,citecolor=blue,urlcolor=blue]{hyperref}

\usepackage{stfloats}

\begin{document}

\AddToShipoutPictureFG*{%
  \AtPageUpperLeft{\raisebox{-1.2cm}{\makebox[\paperwidth][r]{\small MCNET-26-045\hspace*{1.6cm}}}}}

\title{Simulation of Heavy Neutral Lepton production and decay with the Sherpa event generator}
\titlerunning{Simulation of HNL production and decay with Sherpa}

\author{Antonia B\"ahr\thanksref{e0,addr1}
  \and Marzieh Bahmani\thanksref{e1,addr2}
  \and Frank Siegert\thanksref{e2,addr1}}
\authorrunning{A. B\"ahr, M. Bahmani, F. Siegert}
\thankstext{e0}{e-mail: \href{mailto:antonia.baehr@pik-potsdam.de}{antonia.baehr@pik-potsdam.de}}
\thankstext{e1}{e-mail: \href{mailto:marzieh.bahmani@physik.hu-berlin.de}{marzieh.bahmani@physik.hu-berlin.de}}
\thankstext{e2}{e-mail: \href{mailto:frank.siegert@tu-dresden.de}{frank.siegert@tu-dresden.de}}
\institute{Institut f\"ur Kern- und Teilchenphysik, TU Dresden, Dresden, Germany\label{addr1}
  \and
  Institut f\"ur Physik, Humboldt-Universit\"at zu Berlin, Berlin, Germany\label{addr2}}

\date{Received: date / Accepted: date}

\maketitle

\begin{abstract}
Heavy neutral leptons (HNL) are well-motivated extensions of the Standard Model that can account for the observed neutrino masses through the type-I seesaw mechanism. For small mixing with the active neutrinos they have macroscopic lifetimes and decay at a displaced vertex, which makes accurate Monte Carlo simulation of their production and decay essential for collider searches and for the interpretation of their results. We present an implementation of HNL production and displaced decay in the \Sherpa{} event generator, covering leptonic and semileptonic decay channels.
This work is the first application of Sherpa's framework for non-prompt hadronic decays to a BSM particle, realised entirely with existing Sherpa functionality.
In this way, the decay of the HNL into arbitrary hadronic final states can be modelled with state-of-the-art methods, including intermediate meson resonances like the $\rho$ with effects from spin correlations and their width included natively. 
Spin correlations are retained through the full decay chain, from the production of the HNL to the decays of its decay products. The resulting polarisation observables, such as the energy sharing between the decay products, distinguish lepton-number-conserving from lepton-number-violating HNL decays and can thus be used to probe the Majorana nature of HNLs.
Combined with multijet-merged predictions for the production process, this establishes \Sherpa{} as a powerful tool for HNL phenomenology and long-lived particle searches at the LHC. The predictions are compared with those of \MGP{} and agree for the production and decay kinematics in the limit of their respective validity.
\end{abstract}

\input{sections/introduction/introduction}

\section{Heavy neutral leptons at collider experiments}
\label{sec:theory}
\input{sections/introduction/HNL_at_LHC.tex}
\section{Implementation}
\label{implementation}
\label{sec:implementation}
\input{sections/methods/methods.tex}
\FloatBarrier
\section{Results}
\label{sec:results}
\input{sections/results/results}
\section{Summary and outlook}
\label{sec:conclusions}
We have presented the implementation of the production and displaced decay of a Majorana heavy neutral lepton in the \Sherpa{} event generator, applying for the first time Sherpa's existing framework for non-prompt hadronic decays to BSM particles, here taken from the \texttt{SM_HeavyN_Meson_NLO} UFO model. This makes several new capabilities available for the decay of the HNL into arbitrary hadronic final states.
The implementation was validated against established \MGPP{} simulations for a benchmark HNL with $m_N=\SI{2}{GeV}$ and $c\tau=\SI{10}{mm}$, in the leptonic decay $N\to e\nu\mu$ and the semileptonic decays $N\to\mu\pi$ and $N\to\mu\rho$, with LNC and LNV events treated separately. Production kinematics, decay lengths and decay distributions agree well between the two generators. The angular distributions of the decay products follow the expectations for polarised heavy-lepton decays, with LNC and LNV events corresponding to negative and positive HNL helicity, respectively.

Beyond this cross-check, the \Sherpa{} implementation provides features not available in the existing \MGPP{} setup. Spin correlations are retained through the subsequent decays of the HNL decay products: 
in $N\to\mu\rho$ for $m_N$ = 2 GeV", the $\rho$ appears predominantly transversely polarised in LNC and longitudinally polarised in LNV decays when measured in the laboratory, which is reflected in the distributions of the decay pions.
In the HNL rest frame the $\rho$ polarisation is the same for both, $f_L = m_N^2/(m_N^2+ 2m_\rho^2)$, which Sherpa reproduces within 1.5\% for $m_N$ = 2–10 GeV. The laboratory-frame LNC/LNV difference results from the different emission directions and decreases with the HNL mass, so the τ-like behaviour found at 2 GeV does not carry over to heavier HNLs.
 Furthermore, the intermediate meson resonances are produced off-shell within the hadronic current, so their finite width and mass distribution follow from state-of-the-art form factor models.
In the production, multijet merging yields harder transverse-momentum spectra than the shower-only predictions and thus a more reliable description of the high-$p_T$ region.
\Sherpa{} thus provides a powerful tool for HNL phenomenology and long-lived-particle searches.

Future work includes further decay channels such as the neutral-current decays into a neutrino and a neutral meson, and setups for fixed-target experiments such as SHiP~\cite{collaboration_facility_2015,tastet_searching_2021}, where accurate simulations are equally essential for the interpretation of experimental results.

The \Sherpa{} run cards, the \MGaMC{} cards and the analysis code used for this work are available at \cite{bahmani_zenodo_2026}.

\begin{acknowledgements}
We thank Stefan H\"oche for advice on \Comix{} and Richard Ruiz for support with the \texttt{SM\_HeavyN\_Meson\_NLO} UFO model. We thank Michael Kobel for comments on the Majorana description. We are also grateful to Heiko Lacker for his advice and continuous support.

\end{acknowledgements}

\noindent\textbf{Data Availability Statement} This manuscript has associated data in a data repository. [Authors' comment: The \Sherpa{} run cards, the \MGaMC{} cards and the analysis code are available at Ref.~\cite{bahmani_zenodo_2026}.]

\noindent\textbf{Code Availability Statement} This manuscript has associated code/software in a data repository. [Authors' comment: see Ref.~\cite{bahmani_zenodo_2026}.]

\bibliographystyle{spphys}
\bibliography{sources_HNL_sherpa}
\end{document}

%% file: sections/introduction/introduction.tex
\section{Introduction}
\label{sec:intro}

The observation of neutrino oscillations~\cite{super-kamiokande_collaboration_evidence_1998,SNO2002} has established that neutrinos possess non-zero masses, providing clear evidence for physics beyond the Standard Model (SM). While oscillation experiments measure the neutrino mass splittings precisely, the absolute mass scale is still unknown and only upper limits exist~\cite{aker_direct_2022}. The SM explains neither the origin of neutrino masses nor the large hierarchy between the neutrino masses and those of the charged fermions. Among the proposed extensions of the SM, the Type-I seesaw mechanism~\cite{minkowski_e_1977,GellMannRamondSlansky1979,yanagida_horizontal_1980,MohapatraSenjanovic1980} offers one of the simplest and most appealing solutions. 

By introducing gauge-singlet right-handed neutrinos with a Majorana mass term, it naturally generates small masses for the observed light neutrinos while predicting additional heavy neutral leptons (HNLs). These couple to the $W$ and $Z$ bosons only through their small mixing $|U|$ with the active neutrinos. In the minimal scenario HNLs are Majorana
particles, i.e. their own antiparticles, while extensions with approximate
lepton-number conservation lead to pseudo-Dirac HNLs.

HNLs are particularly attractive from a phenomenological perspective~\cite{atre_search_2009,drewes_phenomenology_2013,abdullahi_present_2023}. Depending on their masses and mixing with the active neutrinos, they can be produced at collider experiments and may have macroscopic decay lengths, leading to distinctive displaced-vertex signatures. Such signatures are actively searched for at the Large Hadron Collider (LHC) by the ATLAS~\cite{collaboration_search_2019,atlas_collaboration_search_2023,aad_search_2025} and CMS~\cite{CMS_displacedHNL,CMS_displacedHNL_jet} collaborations, making HNLs a benchmark scenario for long-lived particle searches.

The interpretation of these searches relies on accurate Monte Carlo (MC) event simulations. Besides predicting production rates and kinematic distributions, event generators must correctly model the polarisation and spin-correlation effects that arise from the chiral structure of the weak interaction and the Majorana nature of the HNL. These effects are particularly important in studies that aim to distinguish lepton-number-conserving (LNC) from lepton-number-violating (LNV) processes through the angular distributions of the HNL decay products~\cite{ruiz_quantitative_2021,tastet_searching_2021}.

To date, most collider studies of HNLs, see e.g.\ Refs.~\cite{degrande_fully-automated_2016,atlas_collaboration_search_2023,aad_search_2025,bahmani_techniques_2025}, have relied on events generated with \MGaMC{}~\cite{alwall_automated_2014} and showered with \Pythia{}8~\cite{sjostrand_introduction_2015}. While this framework has proven highly successful, independent implementations in other event generators are essential, both for cross-validation and for exploiting generator-specific capabilities. \Sherpa{}~\cite{bothmann_event_2024} can simulate arbitrary models also beyond the SM through its UFO interface~\cite{degrande_ufo_2012,hoche_beyond_2015}, but a dedicated implementation and validation of HNL production and displaced decay has not been available so far. \Sherpa{} offers a consistent treatment of spin correlations from production through to hadron-level decays, as well as multijet merging for the description of hard QCD radiation.

In this work, we present the implementation of HNL production and decay in \Sherpa{} and its validation against established \MGP{} (\MGPP{}) simulations, based on the work presented in Ref.~\cite{baehr_simulation_2026}. Our main contributions are:
\begin{itemize}
    \item the simulation of displaced Majorana HNL decays in \Sherpa{}'s hadron- and $\tau$-decay module \Hadrons{}, with a treatment of the Majorana fermion flow that is consistent between production and decay and is realised entirely through the run-card settings of the existing currents;
  \item a validation of the production kinematics and of leptonic ($N\to e\nu\mu$) and semileptonic ($N\to\pi\mu$, $N\to\rho\mu$) decays, with LNC and LNV events treated separately;
    \item spin correlations retained through the subsequent decays of the HNL decay products, which are not available in the existing \MGPP{} setup, namely through $\rho^\pm \to \pi^\pm\pi^0$ and in decays of $\tau$ leptons from HNL decays.
\end{itemize}

The paper is organised as follows. Section~\ref{sec:theory} summarises HNL production, decay modes and polarisation effects. Section~\ref{sec:implementation} describes the implementation in \Sherpa{}, and Section~\ref{sec:setup} the \MGPP{} reference samples and the analysis setup. The validation against \MGPP{} and the new capabilities of the \Sherpa{} implementation are presented in Section~\ref{sec:results}, and Section~\ref{sec:conclusions} summarises our findings.

%% file: sections/introduction/HNL_at_LHC.tex
\subsection{Heavy neutral leptons in the type-I seesaw}
\label{sec:theory_seesaw}

In the type-I seesaw mechanism, gauge-singlet right-handed neutrinos $\nu_R$ are added to the SM, together with a Yukawa coupling to the Higgs field and a Majorana mass term,
\begin{equation}
  \mathcal{L} \supset -\,y_\nu\,\bar{L}\,\tilde{H}\,\nu_R
  \;-\; \frac{1}{2}\,M_R\,\overline{\nu_R^{c}}\,\nu_R + \text{h.c.},
  \label{eq:seesaw}
\end{equation}
After electroweak symmetry
breaking, the Yukawa coupling generates a Dirac mass  $m_D = y_\nu v/\sqrt{2}$. In the seesaw limit $M_R \gg m_D$, diagonalising the neutrino mass matrix gives
light neutrino masses $m_\nu \approx m_D^2/M_R$ and heavy mass eigenstates with
$M_N \approx M_R$, the HNLs. These are predominantly gauge singlets and interact
with the $W$ and $Z$ bosons only through their mixing with the active neutrinos,
$|U| \approx m_D/M_R$. 
In the minimal type-I seesaw mechanism, the light-neutrino mass fixes the mixing to $|U_{\alpha N}|^2 \simeq m_\nu/M_N$, which gives $|U_{\alpha N}|^2 \sim 10^{-11}$ for $m_\nu \sim 0.05$~eV and $M_N \sim 1$~GeV, far below the reach of current experiments. Much larger mixings are possible in extensions with an approximate lepton-number symmetry~\cite{kersten_2007,atre_search_2009,drewes_phenomenology_2013,abdullahi_present_2023}, in which the light-neutrino masses are controlled by small symmetry-breaking parameters, so that $|U_{\alpha N}|^2 \simeq m_\nu/M_N$ no longer holds. Following common practice~\cite{degrande_fully-automated_2016}, we therefore treat $M_N$ and $|U_{\alpha N}|^2$ as independent parameters. Our implementation provides both Majorana and Dirac HNLs, which correspond to the limits of maximal and vanishing LNV, respectively; realistic models with an approximate symmetry lie between these two limits~\cite{anamiati_2016}.

We consider a single Majorana HNL, denoted by $N$, that interacts with the SM only via the mixing. Both the production and the decay of the HNL proceed through the mixing. Its total width scales as $\Gamma_N \propto G_F^2 M_N^5 |U|^2$, so for masses of a few GeV and small mixing its proper decay length becomes macroscopic. This leads to the displaced-vertex signature targeted by the searches discussed in Section~\ref{sec:intro}. In the following, we describe the production and decay channels (Section~\ref{sec:HNL_production}) considered in this work and the helicity effects that shape the angular distribution of the decay products (Section~\ref{sec:helicity_effects}).

\subsection{Production and decay}
\label{sec:HNL_production}
 At the LHC, the HNL is produced in Drell-Yan processes together with a prompt lepton of flavour $\alpha$ as shown in Figure~\ref{fig:HNL_production}: dominantly via charged currents, $q\bar{q}'\to W^{\pm}\to N\ell_\alpha^{\pm}$, and with a smaller rate via neutral currents, $q\bar{q}\to Z\to N\nu_\alpha$. Since the treatment of the HNL decay described below does not depend on the production process, all production modes are simulated in the same way. For the validation, we use $W$-mediated production, which is the benchmark of the displaced-vertex searches and of the reference \MGPP{} samples. Throughout this work, the prompt lepton is a muon, $\alpha=\mu$.

\begin{figure*}[!tbp]
    \centering
    \resizebox{0.45\textwidth}{!}{
        \begin{tikzpicture}
        \begin{feynman}[every blob={/tikz/fill=gray!30,/tikz/inner sep=2pt}]
            \vertex (vertex_start) at (3,0);
            \vertex (vertex_end) at (5,0);
            \vertex (lepton_out) at (6.5,1) {\(\ell_{\alpha}\)};
            \vertex (HNL_out) at (6.5,-1) {\(N\)};
            \vertex[blob] (blob_top) at (1.25, 1.5) {\(h\)};
            \vertex[blob] (blob_bottom) at (1.25, -1.5) {\(h\)};
            \vertex (left_bottom_1) at (-0.25,-1.35);
            \vertex (left_bottom_2) at (-0.25,-1.5);
            \vertex (left_bottom_3) at (-0.25,-1.65);
            \vertex (left_bottom_1_out) at (0.9,-1.35);
            \vertex (left_bottom_2_out) at (0.9,-1.5);
            \vertex (left_bottom_3_out) at (0.9,-1.65);
            \vertex (right_bottom_2) at (2.75,-1.5);
            \vertex (right_bottom_3) at (2.75,-1.65);
            \vertex (right_bottom_2_out) at (1.6,-1.5);
            \vertex (right_bottom_3_out) at (1.6,-1.65);
            \vertex (left_top_1) at (-0.25,1.35);
            \vertex (left_top_2) at (-0.25,1.5);
            \vertex (left_top_3) at (-0.25,1.65);
            \vertex (left_top_1_out) at (0.9,1.35);
            \vertex (left_top_2_out) at (0.9,1.5);
            \vertex (left_top_3_out) at (0.9,1.65);
            \vertex (right_top_2) at (2.75,1.5);
            \vertex (right_top_3) at (2.75,1.65);
            \vertex (right_top_2_out) at (1.6,1.5);
            \vertex (right_top_3_out) at (1.6,1.65);
            \diagram* {
                (blob_top) -- [fermion, edge label=\(q\)] (vertex_start) -- [boson, edge label=\(W^{\pm}/Z\)] (vertex_end),
                (vertex_end) -- [fermion] (lepton_out),
                (vertex_end) -- [scalar] (HNL_out),
                (blob_bottom) -- [anti fermion, edge label'=\(\overline{q}^{(\prime)}\)] (vertex_start),
                (left_bottom_1) -- [fermion] (left_bottom_1_out),
                (left_bottom_2) -- [fermion] (left_bottom_2_out),
                (left_bottom_3) -- [fermion] (left_bottom_3_out),
                (left_top_1) -- [fermion] (left_top_1_out),
                (left_top_2) -- [fermion] (left_top_2_out),
                (left_top_3) -- [fermion] (left_top_3_out),
                (right_bottom_2) -- [anti fermion] (right_bottom_2_out),
                (right_bottom_3) -- [anti fermion] (right_bottom_3_out),
                (right_top_2) -- [anti fermion] (right_top_2_out),
                (right_top_3) -- [anti fermion] (right_top_3_out),
            };
        \end{feynman}
        \end{tikzpicture}}
       \caption{Production of an HNL at the LHC: a quark $q$ and an antiquark $\overline{q}^{(\prime)}$ from the colliding protons $h$ annihilate into a $W^{\pm}$ or $Z$ boson, which decays into the HNL $N$ and a lepton $\ell_\alpha$ of flavour $\alpha$, i.e.\ a charged lepton $\ell_\alpha^{\pm}$ for $W^{\pm}$ and a neutrino $\nu_\alpha$ for $Z$ production.}
    \label{fig:HNL_production}
\end{figure*}
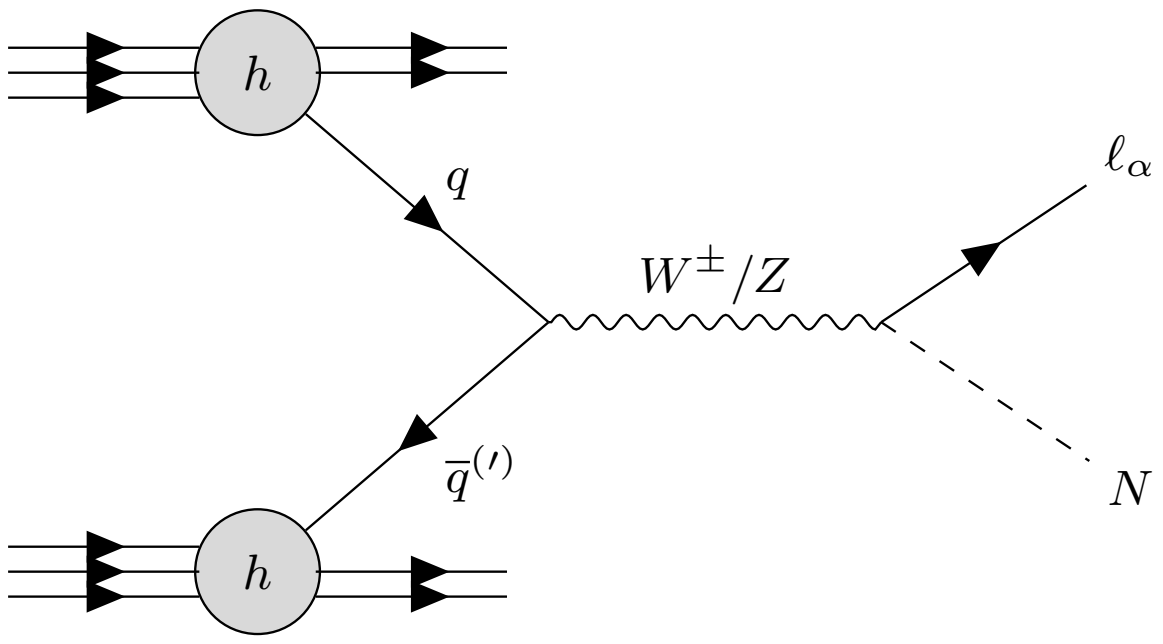
\begin{figure*}[!tbp]
    \centering
    \subfloat[\label{fig:HNL_decay_via_W_boson_leptonic}]{
    \scalebox{1.1}{
        \begin{tikzpicture}
        \begin{feynman}
            \vertex (W2) at (-2, 2);
            \vertex (N2) at (-0.5, 1);
            \vertex (l_2) at (0.5, -0.25) {\(\ell_{\beta}^{\mp}\)};
            \vertex (W_2) at (1, 1);
            \vertex (f1) at (2.5, 2) {\(\ell_{\gamma}^{\pm}\)};
            \vertex (f2) at (2.6, -0.25) {\(\nu_{\gamma}/\overline{\nu}_\gamma\)};
            \diagram*{
                (W2) -- [scalar, edge label'=\(N\)] (N2) -- [fermion] (l_2),
                (N2) -- [boson, edge label=\(W^{\pm *}\)] (W_2),
                (W_2) -- [fermion] (f2),
                (f1) -- [fermion] (W_2),
            };
        \end{feynman}
        \end{tikzpicture}}}
    \qquad
    \subfloat[\label{fig:HNL_decay_via_Z_boson_leptonic}]{
    \scalebox{1.1}{
        \begin{tikzpicture}
        \begin{feynman}
            \vertex (W2) at (-2, 2);
            \vertex (N2) at (-0.5, 1);
            \vertex (l_2) at (0.5, -0.25) {\(\nu_{\beta}/\overline{\nu}_{\beta}\)};
            \vertex (W_2) at (1, 1);
            \vertex (f1) at (2.5, 2) {\(\overline{f}\)};
            \vertex (f2) at (2.5, 0) {\(f\)};
            \diagram*{
                (W2) -- [scalar, edge label'=\(N\)] (N2) -- [fermion] (l_2),
                (N2) -- [boson, edge label=\(Z^{*}\)] (W_2),
                (W_2) -- [fermion] (f2),
                (f1) -- [fermion] (W_2),
            };
        \end{feynman}
        \end{tikzpicture}}}
    \caption{Leptonic HNL decays via \suba an off-shell $W$ boson and \subb an off-shell $Z$ boson, with $f\overline{f}$ a pair of charged leptons or neutrinos. Greek indices denote lepton flavours.}
    \label{fig:HNL_decay_leptonic}
\end{figure*}
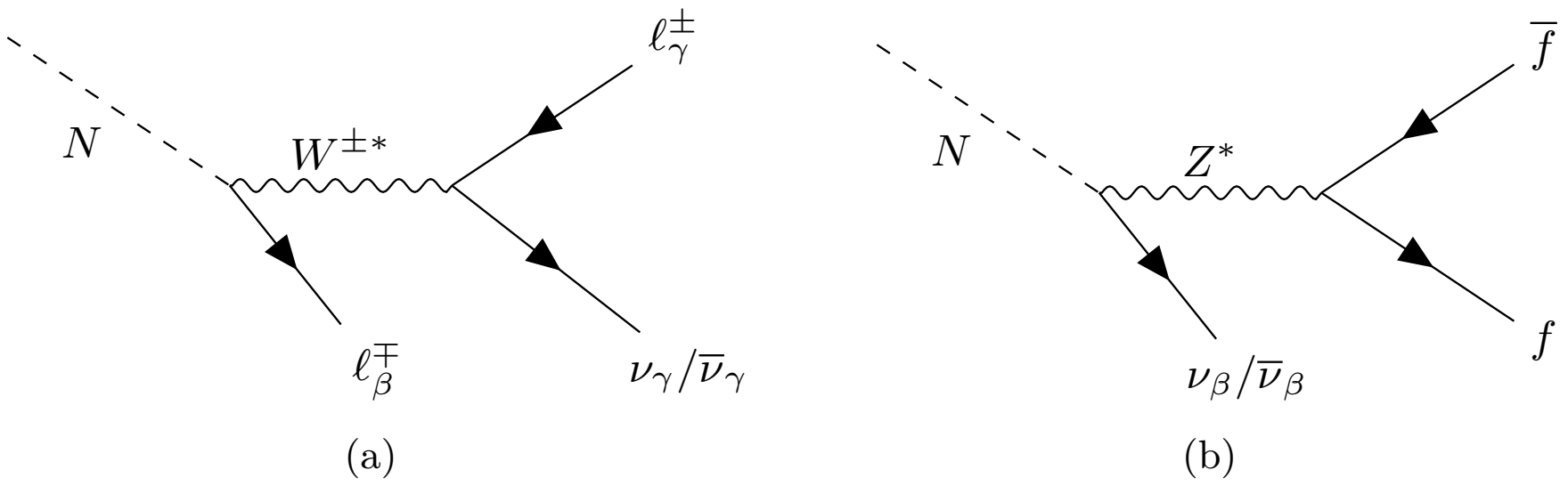

\begin{figure*}[!tbp] 
    \centering
    \subfloat[a][ \label{fig:HNL_decay_via_W_boson_piplus}]{
    \resizebox{0.43\textwidth}{!}{
    \begin{tikzpicture}
            \begin{feynman}
                \vertex (W1) at (-4, 2);
                \vertex (W2) at (-2, 2);
                \vertex (l_2) at (0.5, -0.25){\(l_{\beta}^{\mp}\)};
                \vertex (N2) at (-0.5, 1);
                \vertex (W_2) at (1, 1);
                \vertex (pi02) at (2.45, 1.5);
      
                \vertex (piplus2) at (2.45, 0.5);
                \vertex (piplus2_2) at (2.55, 1);
                \vertex (piplus2_3) at (3.55, 1){\(\pi^{\pm}\)};
                \vertex[blob, shape=ellipse,minimum height=1.5cm,minimum width=0.5cm] (blob) at ( 2.5, 1) {};

                \diagram*{
                    
                    (W2) -- [scalar, edge label'=\(N\)]  (N2) -- [fermion] (l_2),
                    (N2) -- [boson, edge label=\(W^{\pm *}\) ]  (W_2) -- [fermion, edge label'=\(q\) ](piplus2),
                    (pi02) -- [fermion, edge label'=\(\overline{q}\) ] (W_2),
                    (piplus2_2) -- [scalar] (piplus2_3),
                };  

            \end{feynman}
             
         \end{tikzpicture}}
    }
         \qquad
     \subfloat[b][ \label{fig:HNL_decay_via_W_boson_rhomeson}]{
        
     \resizebox{0.47\textwidth}{!}{

            \begin{tikzpicture}
            \begin{feynman}
                \vertex (W1) at (-4, 2);
                \vertex (W2) at (-2, 2);
                \vertex (l_2) at (0.5, -0.25){\(l_{\beta}^{\mp}\)};
                \vertex (N2) at (-0.5, 1);
                \vertex (W_2) at (1, 1);
                \vertex (pi02) at (2.45, 1.5);
      
                \vertex (piplus2) at (2.45, 0.5);
                \vertex (piplus2_2) at (2.55, 1.03);
                \vertex (piplus2_22) at (2.55, 0.97);
                \vertex (piplus2_3) at (3.55, 1.03);
                \vertex (piplus2_33) at (3.55, 0.97);
                \vertex (pi) at (3.55, 1);
                \vertex (piplus3) at (4.45, 1.5){\(\pi^{\pm}\)};
                \vertex (pi03) at (4.45, 0.5){\(\pi ^0\)};
                \vertex[blob, shape=ellipse,minimum height=1.5cm,minimum width=0.5cm] (blob) at ( 2.5, 1) {};

                \diagram*{
                    
                    (W2) -- [scalar, edge label'=\(N\)]  (N2) -- [fermion] (l_2),
                    (N2) -- [boson, edge label=\(W^{\pm *}\) ]  (W_2) -- [fermion, edge label'=\(q\) ](piplus2),
                    (pi02) -- [fermion, edge label'=\(\overline{q}\) ] (W_2),
                    (piplus2_2) -- [plain] (piplus2_3),
                    (piplus2_22) -- [plain, edge label'=\( \, \, \, \rho ^{\pm}\) ] (piplus2_33),
                    (pi) -- [scalar] (piplus3),
                    (pi) -- [scalar] (pi03),
                };

            \end{feynman}
            \end{tikzpicture}}
        }
     \caption[Semileptonic HNL decays via a \wb]{Semileptonic HNL decays via a \wbp\ into \suba $\pi^{\pm}$ and \subb $\rho^{\pm}\to\pi^{\pm}\pi^{0}$.}
        \label{fig:HNL_decay_semileptonic}
        \end{figure*}
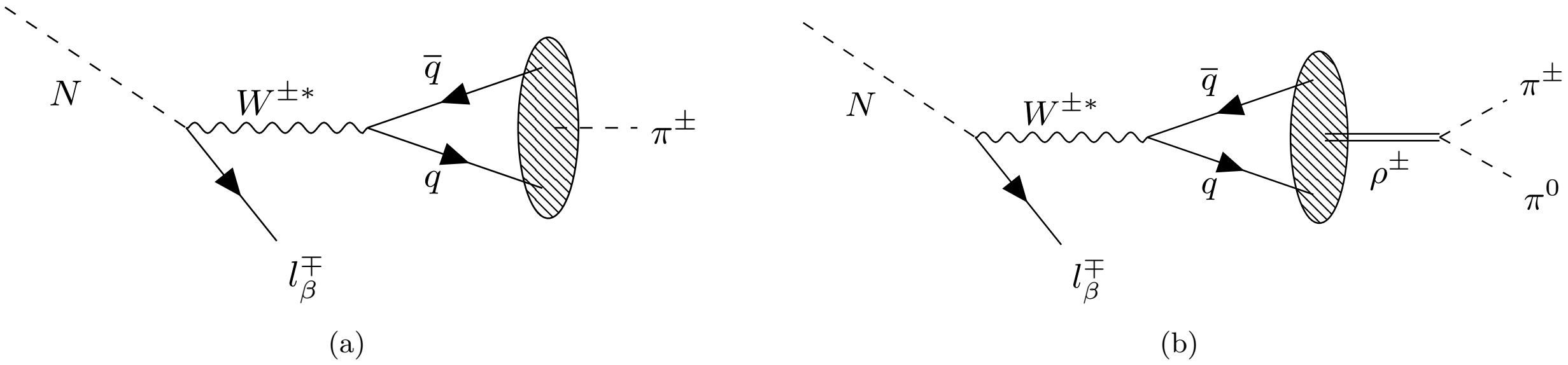
For small mixing and masses of a few GeV, the HNL is long-lived and decays at a displaced vertex via charged-current (CC) or neutral-current (NC) interactions, $N\to\ell_\beta^{\mp}W^{\pm*}$ or $N\to\nu_\beta Z^{*}$, respectively, with an off-shell $W$ or $Z$ boson. As shown in Figure~\ref{fig:HNL_decay_leptonic}, in leptonic decays, the $W^{*}$ decays into a charged lepton and a neutrino and the $Z^{*}$ into a pair of charged leptons or neutrinos. The same final state can be reached through both currents: for example, $N\to\mu^-\mu^+\nu_\mu$ proceeds via $N\to\mu^-W^{+*}$ with $W^{+*}\to\mu^+\nu_\mu$ (CC) and via $N\to\nu_\mu Z^{*}$ with $Z^{*}\to\mu^+\mu^-$ (NC). Such amplitudes interfere and are both included in the simulation. Final states with different charged-lepton flavours, such as $N\to e^-\mu^+\nu_\mu$, are purely CC. The NC decay into three neutrinos leaves no visible signature and is not simulated. In semileptonic decays as shown in Figure~\ref{fig:HNL_decay_semileptonic}, we consider $N\to\ell_\beta^{\mp}\pi^{\pm}$ and $N\to\ell_\beta^{\mp}\rho^{\pm}$ via a $W^{*}$, with $\rho^\pm\to\pi^\pm\pi^0$ ($\approx 100\%$~\cite{pdg_2026}); we restrict the semileptonic decays to the CC channels, which produce a displaced charged lepton as required in the searches considered here. The NC decays into a neutrino and a neutral meson, such as $N\to\nu\pi^0$ or $N\to\nu\rho^0$, have rates of similar size but lead to different final states, so they do not interfere with the CC decays. They can be simulated with the same hadronic currents, for example $N\to\nu\rho^0\to\nu\pi^+\pi^-$, which yields a displaced vertex with two opposite-charge tracks, and are left for future work. 
        \begin{table*}[!tbp]
            \centering
            \renewcommand{\arraystretch}{1.25}
            \begin{tabular}{|p{0.30\textwidth} p{0.25\textwidth} p{0.36\textwidth}|}
                \hline
                \textbf{Category} &
                \textbf{HNL decay} &
                \makecell{\textbf{Subsequent boson decay}/ \\ \textbf{final state}} \\
                
            \hline
            Leptonic (via $W^{\pm *}$) 
            & $N \to l_{\beta}^{\mp}\, W^{\pm *}$ 
            & $W^{\pm *} \to l_{\gamma}^{\pm}\,\nu_\gamma \; (\text{or } l_{\gamma}^{\pm}\,\bar\nu_\gamma)$ \\
            & & Final state: $\mu$ \& $l_{\beta}^{\mp}\,l_{\gamma}^{\pm}\,\nu_\gamma$ \\
            \hline
            Leptonic (via $Z^*$) 
            & $N \to \nu_\beta\, Z^{*}$ \; $\bar\nu_\beta\, Z^{*}$
            & $Z^{*} \to l_{\gamma}^{+}l_{\gamma}^{-}$ \\
            & & Final state: $\mu$ \& $\nu_\beta\,l_{\gamma}^{+}l_{\gamma}^{-}$ \\
            \hline
            Semileptonic (via $W^{\pm *}$)
            & $N \to l_{\beta}^{\mp}\, W^{\pm *}$
            & $W^{\pm *} \to \pi^{\pm}$ \\
            & & Final state: $\mu$ \& $l_{\beta}^{\mp}\,\pi^{\pm}$ \\
            \hline
            Semileptonic (via $W^{\pm *}$)
            & $N \to l_{\beta}^{\mp}\, W^{\pm *}$
            & $W^{\pm *} \to \rho^{\pm}$, \quad $\rho^{\pm}\to \pi^{\pm}\pi^0\ $ \\
            & & Final state: $\mu$ \& $l_{\beta}^{\mp}\,\pi^{\pm}\pi^{0}$ \\
            \hline

            \end{tabular}
          \caption[Summary of the HNL decay channels]{HNL decay channels considered in this work. The final states include the prompt muon from the HNL production; $\beta, \gamma \in \{e, \mu, \tau\}$.}
            
            \label{tab:HNL_decay_channels}
            \end{table*}

The simulated channels are summarised in Table~\ref{tab:HNL_decay_channels}. The listed final states include the prompt lepton from the HNL production, whose flavour is set to $\alpha=\mu$ without loss of generality. In LNC decays the prompt muon has the opposite charge to the displaced lepton $\ell_\beta$, while in LNV decays, which occur only for Majorana HNLs, it has the same charge. 
\subsection{Helicity of the HNL and angular distributions of its decay products}
\label{sec:helicity_effects}
\subsubsection{Helicity of the HNL in LNC and LNV events}
\label{sec:helicity_LNC_LNV}
The HNL is produced with a definite helicity, which determines the angular distributions of its decay products~\cite{ruiz_quantitative_2021,tastet_searching_2021}. Since the $W$ boson couples only to left-chiral fields and both the prompt lepton and the HNL are light compared with $m_W$, their helicities are fixed by the chiral structure of the interaction, up to corrections of order $m/E$. Produced together with $\ell_\alpha^-$ ($\ell_\alpha^+$), the HNL therefore behaves like an antineutrino (neutrino) with positive (negative) helicity. 
 Because the HNL is a Majorana fermion, it can couple to the $\nu_L$ or the $(\nu_L)^c$ component in production and in decay. If it couples to the same component in both, the event is LNC and the HNL behaves as a negative-helicity particle or a positive-helicity antiparticle. If it couples to different components, the event is LNV: the HNL changes its particle/antiparticle character while keeping its spin and momentum, and thus decays as a positive-helicity particle or a negative-helicity antiparticle~\cite{ruiz_quantitative_2021}. In the following,
 $P_N$ denotes the effective polarisation of the equivalent $\tau^-$ decay; the physical helicity is fixed by the production charge.~\cite{bullock_tau_1993,rouge_tau_1991,Deigaard:2012fqa}.
 

\begin{figure*}[!tbp]
  \centering
  \renewcommand{\arraystretch}{1.2}
  \begin{tabular}{l|c|c}
    & \textbf{$W^\pm$ rest frame} & \textbf{$N$ rest frame} \\
    \hline
    \makecell[l]{\textbf{LNC}\\ $\mu^{+}\mu^{-}$, $\theta_\mu\approx 0$}
    &
    \scalebox{0.75}{%
      \begin{tikzpicture}[baseline=(W.base)]
        \begin{feynman}
          \vertex (W)  at (0,0)   {\(W^{+}\)};
          \vertex (lp) at (-2,0) {\(\mu^{+}\)};
          \vertex (N) at (2,0){\(N\)};
          \diagram*{
            (W) -- [plain, momentum' ={[arrow style=red]\(\hat{s}_{\mu ^{+}}\)}] (lp),
            (N) -- [plain, momentum' ={[arrow style=red]\(\hat{s}_{N}\)}] (W),
          };
          \draw[lowerarrow, black] (W) -- (lp);
          \draw[lowerarrow, black] (W) -- (N);
        \end{feynman}
      \end{tikzpicture}}
    &
    \scalebox{0.75}{%
      \begin{tikzpicture}[baseline=(N.base)]
        \begin{feynman}
          \vertex (N)  at (0,0)   {\(N\)};
          \vertex (lp) at (2,1) {\(\mu^{-}\)};
          \vertex (pi) at (-2,-1){\(\pi^{+}\)};
          \diagram*{
            (lp) -- [plain, momentum' ={[arrow style=red]\(\hat{s}_{\mu ^{-}}\)}] (N),
            (N) -- [plain] (pi),
          };
          \draw[lowerarrow, black] (N) -- (pi);
          \draw[lowerarrow, black] (N) -- (lp);
        \end{feynman}
        \draw[dashed,->] (-2,0) -- (-0.25,0);
        \draw[dashed,->] (0.25,0) -- (2,0);
        \draw[-,thick] (1,0) arc (0:27:1cm);
        \node at (1.3,0.2) {\(\theta_\mu\)};
      \end{tikzpicture}}
    \\[2mm]
    \makecell[l]{\textbf{LNC}\\ $\mu^{-}\mu^{+}$, $\theta_\mu\approx 0$}
    &
    \scalebox{0.75}{%
      \begin{tikzpicture}[baseline=(W.base)]
        \begin{feynman}
          \vertex (W)  at (0,0)   {\(W^{-}\)};
          \vertex (lp) at (-2,0) {\(\mu^{-}\)};
          \vertex (N) at (2,0){\(N\)};
          \diagram*{
            (lp) -- [plain, momentum' ={[arrow style=red]\(\hat{s}_{\mu ^{-}}\)}] (W),
            (W) -- [plain, momentum' ={[arrow style=red]\(\hat{s}_{N}\)}] (N),
          };
          \draw[lowerarrow, black] (W) -- (lp);
          \draw[lowerarrow, black] (W) -- (N);
        \end{feynman}
      \end{tikzpicture}}
    &
    \scalebox{0.75}{%
      \begin{tikzpicture}[baseline=(N.base)]
        \begin{feynman}
          \vertex (N)  at (0,0)   {\(N\)};
          \vertex (lp) at (2,1) {\(\mu^{+}\)};
          \vertex (pi) at (-2,-1){\(\pi^{-}\)};
          \diagram*{
            (N) -- [plain, momentum ={[arrow style=red]\(\hat{s}_{\mu ^{+}}\)}] (lp),
            (N) -- [plain] (pi),
          };
          \draw[lowerarrow, black] (N) -- (pi);
          \draw[lowerarrow, black] (N) -- (lp);
        \end{feynman}
        \draw[dashed,->] (-2,0) -- (-0.25,0);
        \draw[dashed,->] (0.25,0) -- (2,0);
        \draw[-,thick] (1,0) arc (0:27:1cm);
        \node at (1.3,0.2) {\(\theta_\mu\)};
      \end{tikzpicture}}
    \\[2mm]
    \hline
    \makecell[l]{\textbf{LNV}\\ $\mu^{+}\mu^{+}$, $\theta_\mu\approx \pi$}
    &
    \scalebox{0.75}{%
      \begin{tikzpicture}[baseline=(W.base)]
        \begin{feynman}
          \vertex (W)  at (0,0)   {\(W^{+}\)};
          \vertex (lp) at (-2,0) {\(\mu^{+}\)};
          \vertex (N) at (2,0){\(N\)};
          \diagram*{
            (W) -- [plain, momentum' ={[arrow style=red]\(\hat{s}_{\mu ^{+}}\)}] (lp),
            (N) -- [plain, momentum' ={[arrow style=red]\(\hat{s}_{N}\)}] (W),
          };
          \draw[lowerarrow, black] (W) -- (lp);
          \draw[lowerarrow, black] (W) -- (N);
        \end{feynman}
      \end{tikzpicture}}
    &
    \scalebox{0.75}{%
      \begin{tikzpicture}[baseline=(N.base)]
        \draw[-,thick] (1,0) arc (0:-154:1cm);
        \node at (0.2,-0.45) {\(\theta_{\mu}\)};
        \begin{feynman}
          \vertex (N)  at (0,0)   {\(N\)};
          \vertex (lp) at (2,1){\(\pi^{-}\)};
          \vertex (pi) at (-2,-1){\(\mu^{+}\)};
          \diagram*{
            (lp) -- [plain] (N),
            (N) -- [plain, momentum ={[arrow style=red]\(\hat{s}_{\mu ^{+}}\)}] (pi),
          };
          \draw[lowerarrow, black] (N) -- (pi);
          \draw[lowerarrow, black] (N) -- (lp);
        \end{feynman}
        \draw[dashed,->] (-2,0) -- (-0.25,0);
        \draw[dashed,->] (0.25,0) -- (2,0);
      \end{tikzpicture}}
    \\[2mm]
    \makecell[l]{\textbf{LNV}\\ $\mu^{-}\mu^{-}$, $\theta_\mu\approx \pi$}
    &
    \scalebox{0.75}{%
      \begin{tikzpicture}[baseline=(W.base)]
        \begin{feynman}
          \vertex (W)  at (0,0)   {\(W^{-}\)};
          \vertex (lp) at (-2,0) {\(\mu^{-}\)};
          \vertex (N) at (2,0){\(N\)};
          \diagram*{
            (lp) -- [plain, momentum' ={[arrow style=red]\(\hat{s}_{\mu ^{-}}\)}] (W),
            (W) -- [plain, momentum' ={[arrow style=red]\(\hat{s}_{N}\)}] (N),
          };
          \draw[lowerarrow, black] (W) -- (lp);
          \draw[lowerarrow, black] (W) -- (N);
        \end{feynman}
      \end{tikzpicture}}
    &
    \scalebox{0.75}{%
      \begin{tikzpicture}[baseline=(N.base)]
        \draw[-,thick] (1,0) arc (0:-154:1cm);
        \node at (0.2,-0.5) {\(\theta_{\mu}\)};
        \begin{feynman}
          \vertex (N)  at (0,0)   {\(N\)};
          \vertex (lp) at (2,1) {\(\pi^{+}\)};
          \vertex (pi) at (-2,-1){\(\mu^{-}\)};
          \diagram*{
            (lp) -- [plain] (N),
            (pi) -- [plain, momentum' ={[arrow style=red]\(\hat{s}_{\mu ^{-}}\)}] (N),
          };
          \draw[lowerarrow, black] (N) -- (pi);
          \draw[lowerarrow, black] (N) -- (lp);
        \end{feynman}
        \draw[dashed,->] (-2,0) -- (-0.25,0);
        \draw[dashed,->] (0.25,0) -- (2,0);
      \end{tikzpicture}}
    \\[2mm]
  \end{tabular}
  \caption{Momenta (black arrows) and spin orientations $\hat{s}$ (red arrows) in the production $W^\pm\to\mu^\pm N$ in the $W$ rest frame (left) and in the decay $N\to\mu^\mp\pi^\pm$ in the $N$ rest frame (right), for LNC and LNV events. The first (second) muon in each row label is the prompt (displaced) muon. The dashed line indicates the direction of flight of the HNL in the W rest frame, and $\theta_\mu$ is the emission angle of the displaced muon with respect to it.}
  \label{fig:HNL_restframe_schematic_pi}
\end{figure*}
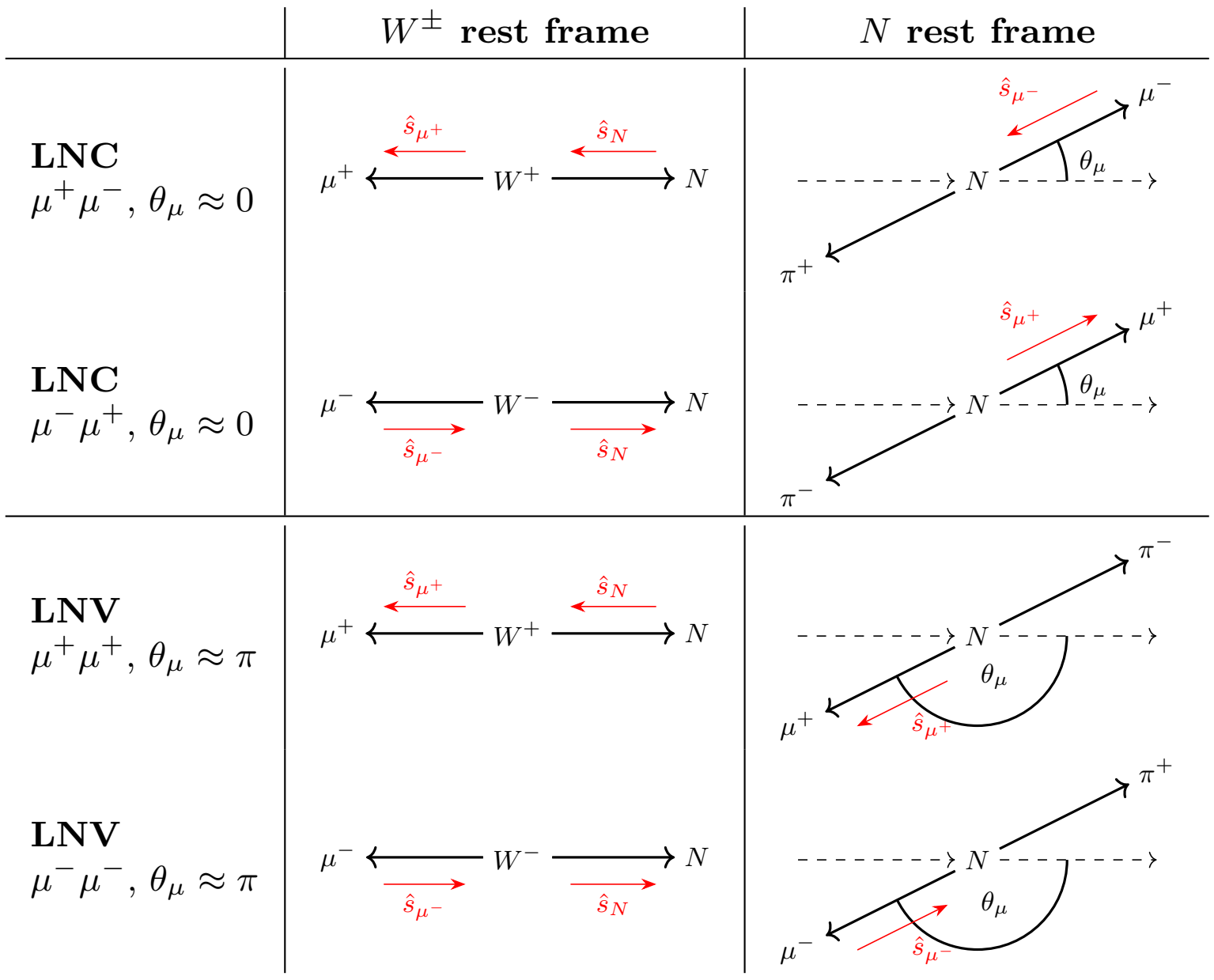
\begin{figure*}[!tbp]
  \centering
  \renewcommand{\arraystretch}{1.2}
  \begin{tabular}{l|c|c|c}
    & \textbf{$W^\pm$ rest frame}
    & \makecell{\textbf{$N$ rest frame}\\ longitudinal $\rho$, $\lambda_\rho=0$\\ (fraction $f_L$)}
    & \makecell{\textbf{$N$ rest frame}\\ transverse $\rho$, $\lambda_\rho=\pm1$\\ (fraction $1-f_L$)} \\
    \hline
    \makecell[l]{\textbf{LNC}\\ $\mu^{+}\mu^{-}$}
    &
    \scalebox{0.6}{%
      \begin{tikzpicture}[baseline=(W.base)]
        \begin{feynman}
          \vertex (W)  at (0,0)   {\(W^{+}\)};
          \vertex (lp) at (-2,0) {\(\mu^{+}\)};
          \vertex (N) at (2,0){\(N\)};
          \diagram*{
            (W) -- [plain, momentum' ={[arrow style=red]\(\hat{s}_{\mu ^{+}}\)}] (lp),
            (N) -- [plain, momentum ={[arrow style=red]\(\hat{s}_{N}\)}] (W),
          };
          \draw[lowerarrow, black] (W) -- (lp);
          \draw[lowerarrow, black] (W) -- (N);
        \end{feynman}
      \end{tikzpicture}}
    &
    \scalebox{0.6}{%
      \begin{tikzpicture}[baseline=(N.base)]
        \begin{feynman}
          \vertex (N)  at (0,0)   {\(N\)};
          \vertex (mu) at (2,1) {\(\mu^{-}\)};
          \vertex (rho) at (-2,-1) {\(\rho^{+}\)};
          \diagram*{
            (mu) -- [plain, momentum' ={[arrow style=red]\(\hat{s}_{\mu^{-}}\)}] (N),
            (N) -- [plain] (rho),
          };
          \draw[lowerarrow, black] (N) -- (mu);
          \draw[lowerarrow, black] (N) -- (rho);
        \end{feynman}
        \draw[dashed,->] (-2,0) -- (-0.25,0);
        \draw[dashed,->] (0.25,0) -- (2,0);
        \draw[-,thick] (1,0) arc (0:27:1cm);
        \node at (1.3,0.2) {\(\theta_\mu\)};
        \node[anchor=north] at (-2,-1.35) {\footnotesize\(\lambda_\rho=0\)};
      \end{tikzpicture}}
    &
    \scalebox{0.6}{%
      \begin{tikzpicture}[baseline=(N.base)]
        \begin{feynman}
          \vertex (N)  at (0,0)   {\(N\)};
          \vertex (mu) at (-2,-1) {\(\mu^{-}\)};
          \vertex (rho) at (2,1) {\(\rho^{+}\)};
          \diagram*{
            (mu) -- [plain, momentum' ={[arrow style=red]\(\hat{s}_{\mu^{-}}\)}] (N),
            (rho) -- [plain, momentum' ={[arrow style=red]\(\hat{s}_{\rho^{+}}\)}] (N),
          };
          \draw[lowerarrow, black] (N) -- (mu);
          \draw[lowerarrow, black] (N) -- (rho);
        \end{feynman}
        \draw[dashed,->] (-2,0) -- (-0.25,0);
        \draw[dashed,->] (0.25,0) -- (2,0);
        \draw[-,thick] (1,0) arc (0:-154:1cm);
        \node at (0.2,-0.45) {\(\theta_\mu\)};
        \node[anchor=south] at (2,1.35) {\footnotesize\(\lambda_\rho=-1\)};
      \end{tikzpicture}}
    \\[2mm]
    \makecell[l]{\textbf{LNC}\\ $\mu^{-}\mu^{+}$}
    &
    \scalebox{0.6}{%
      \begin{tikzpicture}[baseline=(W.base)]
        \begin{feynman}
          \vertex (W)  at (0,0)   {\(W^{-}\)};
          \vertex (lp) at (-2,0) {\(\mu^{-}\)};
          \vertex (N) at (2,0){\(N\)};
          \diagram*{
            (lp) -- [plain, momentum' ={[arrow style=red]\(\hat{s}_{\mu ^{-}}\)}] (W),
            (W) -- [plain, momentum' ={[arrow style=red]\(\hat{s}_{N}\)}] (N),
          };
          \draw[lowerarrow, black] (W) -- (lp);
          \draw[lowerarrow, black] (W) -- (N);
        \end{feynman}
      \end{tikzpicture}}
    &
    \scalebox{0.6}{%
      \begin{tikzpicture}[baseline=(N.base)]
        \begin{feynman}
          \vertex (N)  at (0,0)   {\(N\)};
          \vertex (mu) at (2,1) {\(\mu^{+}\)};
          \vertex (rho) at (-2,-1) {\(\rho^{-}\)};
          \diagram*{
            (N) -- [plain, momentum ={[arrow style=red]\(\hat{s}_{\mu^{+}}\)}] (mu),
            (N) -- [plain] (rho),
          };
          \draw[lowerarrow, black] (N) -- (mu);
          \draw[lowerarrow, black] (N) -- (rho);
        \end{feynman}
        \draw[dashed,->] (-2,0) -- (-0.25,0);
        \draw[dashed,->] (0.25,0) -- (2,0);
        \draw[-,thick] (1,0) arc (0:27:1cm);
        \node at (1.3,0.2) {\(\theta_\mu\)};
        \node[anchor=north] at (-2,-1.35) {\footnotesize\(\lambda_\rho=0\)};
      \end{tikzpicture}}
    &
    \scalebox{0.6}{%
      \begin{tikzpicture}[baseline=(N.base)]
        \begin{feynman}
          \vertex (N)  at (0,0)   {\(N\)};
          \vertex (mu) at (-2,-1) {\(\mu^{+}\)};
          \vertex (rho) at (2,1) {\(\rho^{-}\)};
          \diagram*{
            (N) -- [plain, momentum ={[arrow style=red]\(\hat{s}_{\mu^{+}}\)}] (mu),
            (N) -- [plain, momentum ={[arrow style=red]\(\hat{s}_{\rho^{-}}\)}] (rho),
          };
          \draw[lowerarrow, black] (N) -- (mu);
          \draw[lowerarrow, black] (N) -- (rho);
        \end{feynman}
        \draw[dashed,->] (-2,0) -- (-0.25,0);
        \draw[dashed,->] (0.25,0) -- (2,0);
        \draw[-,thick] (1,0) arc (0:-154:1cm);
        \node at (0.2,-0.45) {\(\theta_\mu\)};
        \node[anchor=south] at (2,1.35) {\footnotesize\(\lambda_\rho=+1\)};
      \end{tikzpicture}}
    \\[2mm]
    \hline
    \makecell[l]{\textbf{LNV}\\ $\mu^{+}\mu^{+}$}
    &
    \scalebox{0.6}{%
      \begin{tikzpicture}[baseline=(W.base)]
        \begin{feynman}
          \vertex (W)  at (0,0)   {\(W^{+}\)};
          \vertex (lp) at (-2,0) {\(\mu^{+}\)};
          \vertex (N) at (2,0){\(N\)};
          \diagram*{
            (W) -- [plain, momentum' ={[arrow style=red]\(\hat{s}_{\mu ^{+}}\)}] (lp),
            (N) -- [plain, momentum ={[arrow style=red]\(\hat{s}_{N}\)}] (W),
          };
          \draw[lowerarrow, black] (W) -- (lp);
          \draw[lowerarrow, black] (W) -- (N);
        \end{feynman}
      \end{tikzpicture}}
    &
    \scalebox{0.6}{%
      \begin{tikzpicture}[baseline=(N.base)]
        \begin{feynman}
          \vertex (N)  at (0,0)   {\(N\)};
          \vertex (mu) at (-2,-1) {\(\mu^{+}\)};
          \vertex (rho) at (2,1) {\(\rho^{-}\)};
          \diagram*{
            (N) -- [plain, momentum ={[arrow style=red]\(\hat{s}_{\mu^{+}}\)}] (mu),
            (N) -- [plain] (rho),
          };
          \draw[lowerarrow, black] (N) -- (mu);
          \draw[lowerarrow, black] (N) -- (rho);
        \end{feynman}
        \draw[dashed,->] (-2,0) -- (-0.25,0);
        \draw[dashed,->] (0.25,0) -- (2,0);
        \draw[-,thick] (1,0) arc (0:-154:1cm);
        \node at (0.2,-0.45) {\(\theta_\mu\)};
        \node[anchor=south] at (2,1.35) {\footnotesize\(\lambda_\rho=0\)};
      \end{tikzpicture}}
    &
    \scalebox{0.6}{%
      \begin{tikzpicture}[baseline=(N.base)]
        \begin{feynman}
          \vertex (N)  at (0,0)   {\(N\)};
          \vertex (mu) at (2,1) {\(\mu^{+}\)};
          \vertex (rho) at (-2,-1) {\(\rho^{-}\)};
          \diagram*{
            (N) -- [plain, momentum ={[arrow style=red]\(\hat{s}_{\mu^{+}}\)}] (mu),
            (N) -- [plain, momentum ={[arrow style=red]\(\hat{s}_{\rho^{-}}\)}] (rho),
          };
          \draw[lowerarrow, black] (N) -- (mu);
          \draw[lowerarrow, black] (N) -- (rho);
        \end{feynman}
        \draw[dashed,->] (-2,0) -- (-0.25,0);
        \draw[dashed,->] (0.25,0) -- (2,0);
        \draw[-,thick] (1,0) arc (0:27:1cm);
        \node at (1.3,0.2) {\(\theta_\mu\)};
        \node[anchor=north] at (-2,-1.35) {\footnotesize\(\lambda_\rho=+1\)};
      \end{tikzpicture}}
    \\[2mm]
    \makecell[l]{\textbf{LNV}\\ $\mu^{-}\mu^{-}$}
    &
    \scalebox{0.6}{%
      \begin{tikzpicture}[baseline=(W.base)]
        \begin{feynman}
          \vertex (W)  at (0,0)   {\(W^{-}\)};
          \vertex (lp) at (-2,0) {\(\mu^{-}\)};
          \vertex (N) at (2,0){\(N\)};
          \diagram*{
            (lp) -- [plain, momentum' ={[arrow style=red]\(\hat{s}_{\mu ^{-}}\)}] (W),
            (W) -- [plain, momentum' ={[arrow style=red]\(\hat{s}_{N}\)}] (N),
          };
          \draw[lowerarrow, black] (W) -- (lp);
          \draw[lowerarrow, black] (W) -- (N);
        \end{feynman}
      \end{tikzpicture}}
    &
    \scalebox{0.6}{%
      \begin{tikzpicture}[baseline=(N.base)]
        \begin{feynman}
          \vertex (N)  at (0,0)   {\(N\)};
          \vertex (mu) at (-2,-1) {\(\mu^{-}\)};
          \vertex (rho) at (2,1) {\(\rho^{+}\)};
          \diagram*{
            (mu) -- [plain, momentum' ={[arrow style=red]\(\hat{s}_{\mu^{-}}\)}] (N),
            (N) -- [plain] (rho),
          };
          \draw[lowerarrow, black] (N) -- (mu);
          \draw[lowerarrow, black] (N) -- (rho);
        \end{feynman}
        \draw[dashed,->] (-2,0) -- (-0.25,0);
        \draw[dashed,->] (0.25,0) -- (2,0);
        \draw[-,thick] (1,0) arc (0:-154:1cm);
        \node at (0.2,-0.45) {\(\theta_\mu\)};
        \node[anchor=south] at (2,1.35) {\footnotesize\(\lambda_\rho=0\)};
      \end{tikzpicture}}
    &
    \scalebox{0.6}{%
      \begin{tikzpicture}[baseline=(N.base)]
        \begin{feynman}
          \vertex (N)  at (0,0)   {\(N\)};
          \vertex (mu) at (2,1) {\(\mu^{-}\)};
          \vertex (rho) at (-2,-1) {\(\rho^{+}\)};
          \diagram*{
            (mu) -- [plain, momentum' ={[arrow style=red]\(\hat{s}_{\mu^{-}}\)}] (N),
            (rho) -- [plain, momentum' ={[arrow style=red]\(\hat{s}_{\rho^{+}}\)}] (N),
          };
          \draw[lowerarrow, black] (N) -- (mu);
          \draw[lowerarrow, black] (N) -- (rho);
        \end{feynman}
        \draw[dashed,->] (-2,0) -- (-0.25,0);
        \draw[dashed,->] (0.25,0) -- (2,0);
        \draw[-,thick] (1,0) arc (0:27:1cm);
        \node at (1.3,0.2) {\(\theta_\mu\)};
        \node[anchor=north] at (-2,-1.35) {\footnotesize\(\lambda_\rho=-1\)};
      \end{tikzpicture}}
    \\[2mm]
  \end{tabular}
  \caption{Momenta (black arrows) and spin orientations $\hat{s}$ (red arrows) in the production
  $W^\pm\to\mu^\pm N$ in the $W$ rest frame (left) and in the decay $N\to\mu^\mp\rho^\pm$ in the
  $N$ rest frame, for a longitudinal (middle) and a transverse (right) $\rho$, for LNC and LNV events.
  The first (second) muon in each row label is the prompt (displaced) muon. The dashed line indicates
  the direction of flight of the HNL, and $\theta_\mu$ is the emission angle of the displaced muon
  with respect to it; the $\rho$ is emitted back to back with the muon. A longitudinal $\rho$ carries
  no spin along the decay axis, so, similar to the pion, the muon helicity fixes the configuration:
  $\theta_\mu\approx 0$ for LNC and $\theta_\mu\approx\pi$ for LNV. A transverse $\rho$ carries one
  unit of spin along the axis, which reverses the preferred direction.}
  \label{fig:HNL_restframe_schematic_rho}
\end{figure*}
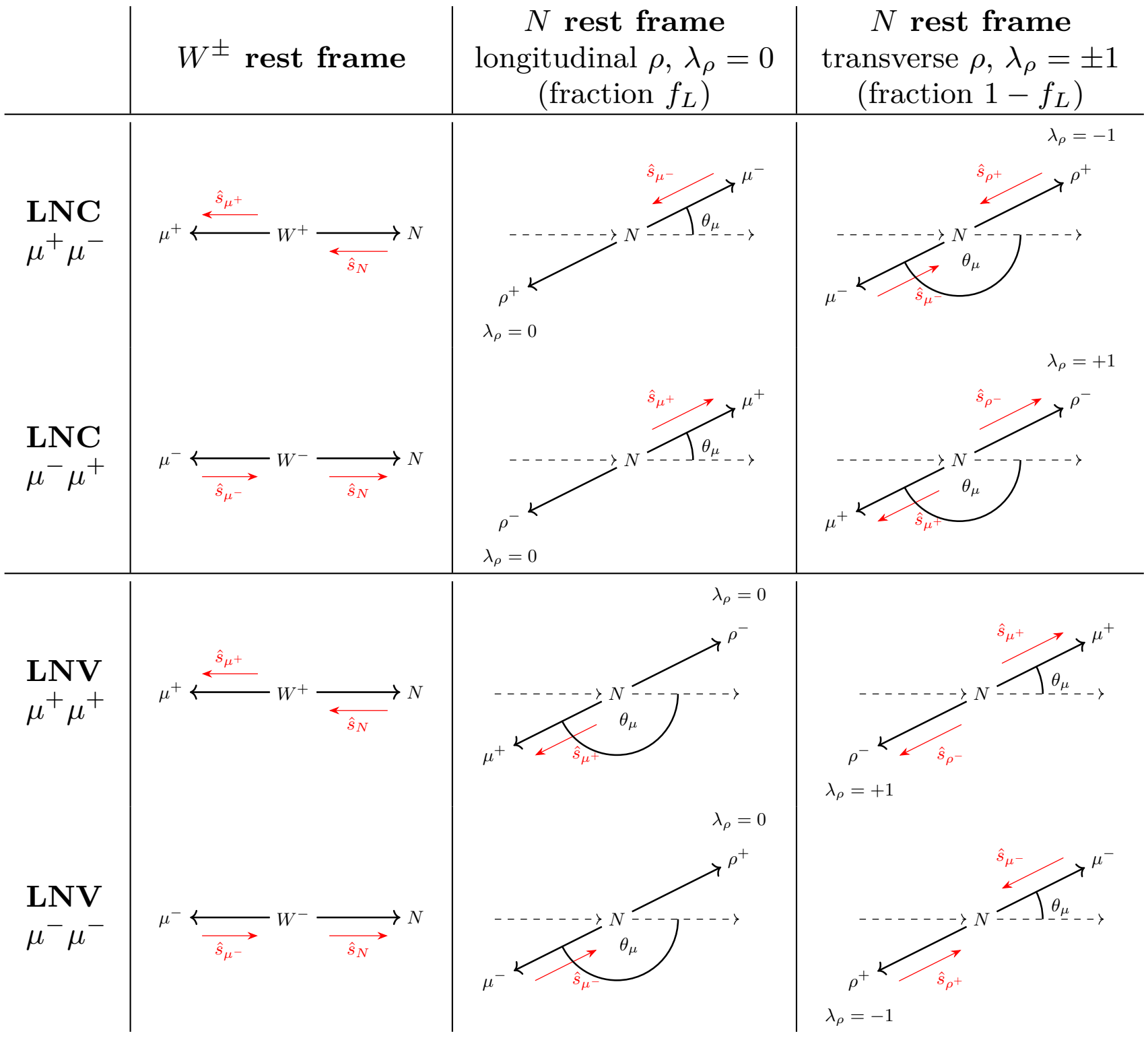

\subsubsection{\texorpdfstring{$N\to\mu\pi$}{N -> mu pi} decays}
\label{sec:helicity_pi}
Figure~\ref{fig:HNL_restframe_schematic_pi} illustrates the possible spin configurations of the $N\to\mu\pi$ decay.
Since the $W$ boson couples only to left-chiral fields and the muons are relativistic, the muon helicities are fixed by the chiral structure of the interaction.
In the $W$ rest frame, the prompt muon and the HNL are emitted back-to-back, so angular-momentum conservation fixes the HNL spin along its direction of flight.
The pion carries no spin, such that in the $N$ rest frame the HNL spin must be carried by the displaced muon, whose helicity is again fixed by its charge.
Angular-momentum conservation therefore determines the preferred emission direction of the displaced muon relative to the HNL direction of flight.
In LNC events, where the prompt and displaced muons have opposite charges, the displaced muon is preferentially emitted along the HNL direction of flight ($\theta_\mu \approx 0$).
In LNV events, with same-sign muons, it is preferentially emitted opposite to it ($\theta_\mu \approx \pi$).
A detailed discussion of all helicity configurations is given in Ref.~\cite{baehr_simulation_2026}.
Therefore, the helicity of the decaying HNL is reflected in the angular distributions of its decay products. We describe them by the emission angle $\theta_{c}$ of a decay product $c$ in the parent rest frame, measured with respect to the parent's direction of flight. The expected distributions follow from those of
polarised $\tau$ decays~\cite{bullock_tau_1993,rouge_tau_1991}, with $P_N=-1$ ($+1$) for LNC (LNV) events in the following. 

For $N\to\mu\pi$, the muon emission
angle follows
\begin{align}
	\frac{1}{\Gamma}\frac{\mathrm{d}\Gamma}{\mathrm{d}\cos\theta_{\mu}}
	= \frac{1}{2}\left(1 - P_N\cos\theta_{\mu}\right).
	\label{eq:angular_distribution_pi}
\end{align}

\subsubsection{\texorpdfstring{$N\to\mu\rho$}{N -> mu rho} decays}
\label{sec:helicity_rho}
For $N\to\mu\rho$, the asymmetry is reduced by the vector nature of the $\rho$,
\begin{align}
	\frac{1}{\Gamma}\frac{\mathrm{d}\Gamma}{\mathrm{d}\cos\theta_{\mu}}
	= \frac{1}{2}\left(1 - b\,P_N\cos\theta_{\mu}\right),
	\qquad b = \frac{m_N^2 - 2m_{\rho}^2}{m_N^2 + 2m_{\rho}^2} ,
	\label{eq:rho_angular_distr}
\end{align}
The coefficient $b$ reflects the polarisation of the $\rho$ meson at the decay vertex. In the HNL rest
frame, the $\rho$ is produced with helicity $\lambda_\rho = 0$ (longitudinal) with probability
\begin{align}
	f_L = \frac{m_N^2}{m_N^2 + 2m_\rho^2} ,
	\label{eq:fL_rho}
\end{align}
and with $\lambda_\rho = \pm 1$ (transverse) with probability $1-f_L$, so that $b = 2f_L - 1$ which is the difference between the longitudinal and transverse fractions. This is the same structure as
for the $\rho$ in $\tau\to\rho\nu$ decays, with $m_\tau$ replaced by $m_N$~\cite{bullock_tau_1993}. The longitudinal fraction does not depend on the HNL helicity,
and is therefore the same for LNC and LNV decays; what differs is the preferred emission direction
(Figure~\ref{fig:HNL_restframe_schematic_rho}). A longitudinal $\rho$ carries no spin along the decay axis,
so that, as for the pion, the muon helicity fixes the configuration and the $\rho$ is emitted
preferentially opposite to (along) the HNL direction of flight in LNC (LNV) events. A transverse $\rho$
carries one unit of spin along the axis, which reverses the preferred direction.

The decay $\rho^\pm\to\pi^\pm\pi^0$ of a vector meson into two pseudoscalars follows from the Wigner
functions $d^1_{\lambda_\rho 0}(\theta_\pi)$, with $d^1_{00} = \cos\theta_\pi$ and
$d^1_{\pm1,0} = \mp\sin\theta_\pi/\sqrt{2}$~\cite{jacob_general_1959,richman_helicity_1984,haber_spin_1994},
\begin{align}
	\frac{1}{\Gamma}\frac{\mathrm{d}\Gamma}{\mathrm{d}\cos\theta_\pi}
	= \frac{3}{2}\,f_L\cos^2\theta_\pi + \frac{3}{4}\,(1-f_L)\sin^2\theta_\pi ,
	\label{eq:rho_pion_angular_distr}
\end{align}
where $\theta_\pi$ is the emission angle of the $\pi^\pm$ in the $\rho$ rest frame with respect to a
chosen axis, and $f_L$ is the longitudinal fraction along that axis. Transversely (longitudinally)
polarised $\rho$ mesons give $\sin^2\theta_\pi$ ($\cos^2\theta_\pi$) distributions. With the $\rho$ direction in the HNL rest frame as axis (helicity frame),
$f_L$ is given by Eq.~\eqref{eq:fL_rho}.

In an experiment, the natural axis is instead the $\rho$ flight direction in the laboratory. The
cosine of the pion angle with respect to this axis can be obtained from the laboratory momenta of
the two pions alone, without boosting into the $\rho$ rest frame,
\begin{align}
	\Upsilon = \frac{m_{\pi\pi}}{\sqrt{m_{\pi\pi}^2 - 4m_\pi^2}}\,
	\frac{E_{\pi^\pm} - E_{\pi^0}}{\left|\vec p_{\pi^\pm} + \vec p_{\pi^0}\right|} ,
	\label{eq:upsilon}
\end{align}
where $m_{\pi\pi}$ is the invariant mass of the pion pair and the small $\pi^\pm$--$\pi^0$ mass
difference is neglected. This observable has been used to exploit the $\tau$ polarisation in
$\tau\to\rho\nu$ decays~\cite{rouge_tau_1991}, for example in searches for charged Higgs
bosons decaying via $H^\pm\to\tau^\pm\nu_\tau$~\cite{Bahmani:2019thesis,ATLAS:2018gfm} and in
measurements of the $\tau$ polarisation~\cite{ATLAS:2017xsd}. $\Upsilon$ follows Eq.~\eqref{eq:rho_pion_angular_distr} with $\cos\theta_\pi$
replaced by $\Upsilon$ and $f_L$ the longitudinal fraction along the laboratory axis. The two axes,
however, do not coincide: the pion energy fraction and $\Upsilon$ measure $\theta_\pi$ with respect to
the $\rho$ flight direction in the laboratory, whereas Eq.~\eqref{eq:fL_rho} refers to the $\rho$
direction in the HNL rest frame. 

In the $\rho$ rest frame the two axes differ by an angle $\omega$. Consider a $\rho$ emitted at an
angle $\theta$ with respect to the HNL direction of flight in the HNL rest frame, with velocity
$\beta^*$ and Lorentz factor $\gamma^*$, and an HNL velocity $\beta_N$ in the laboratory. In the
$\rho$ rest frame, the helicity axis $\hat n$ points opposite to the motion of the HNL rest frame,
and the laboratory axis opposite to the velocity of the laboratory in the $\rho$ rest frame, which is obtained by applying the Lorentz
transformation~\cite{pdg_2026} along $\hat n$ to the laboratory four-velocity.

\begin{figure*}[!tbp]
  \centering
  \includegraphics[width=0.9\textwidth]{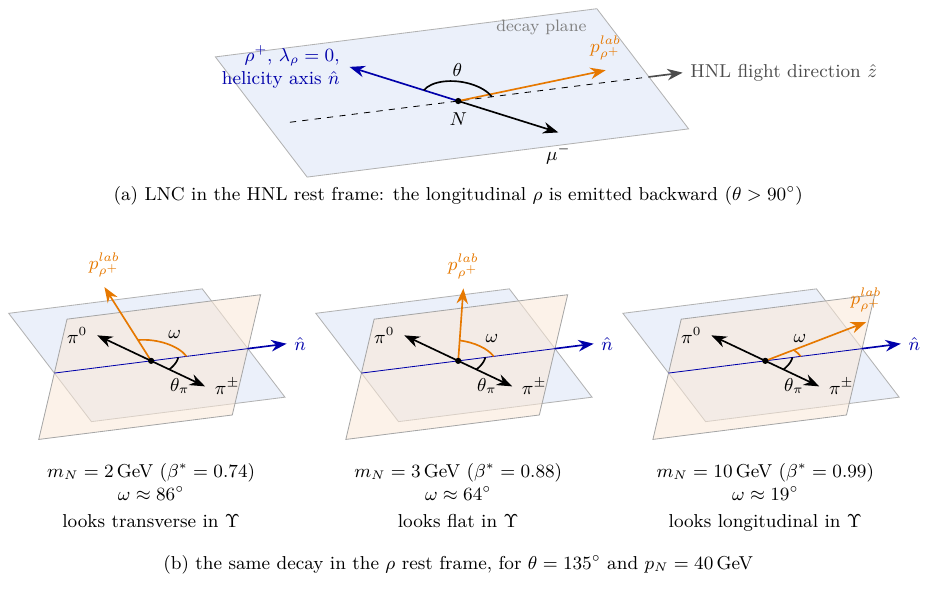}

  \caption{Axis tilt for LNC events.
  (a)~In the HNL rest frame, a longitudinal $\rho^+$ ($\lambda_\rho = 0$) from
  $N\to\mu^-\rho^+$ is emitted preferentially backward with respect to the HNL
  flight direction $\hat z$. The decay plane (blue) is spanned by $\hat z$ and the
  $\rho$ momentum. Since both boosts involved (laboratory $\to N$ along $\hat z$,
  $N\to\rho$ along the $\rho$ momentum) lie in this plane, it is the same plane in
  the laboratory, HNL and $\rho$ rest frames. The orange arrow indicates the $\rho$
  direction in the laboratory (shown for $m_N = 3$\,GeV), which is forward despite
  the backward emission.
  (b)~The same decay seen in the $\rho$ rest frame, for an example emission angle
  $\theta = 135^\circ$ and $p_N = 40$\,GeV. The helicity axis $\hat n$ (the $\rho$
  direction in the HNL rest frame) and the laboratory axis (the $\rho$ direction in
  the laboratory, orange arrow) both lie in the decay plane and are tilted with
  respect to each other by the angle $\omega$ [Eq.~\eqref{eq:omega_general}],
  a rotation within that plane.
  The pions are emitted back to back at an angle $\theta_\pi$ to $\hat n$, in a
  plane (light orange) that contains $\hat n$ but in general not the laboratory
  axis; the two planes intersect along $\hat n$.}
  \label{fig:omega_schematic_LNC}
\end{figure*}

In the HNL rest frame, the laboratory moves with
velocity $-\beta_N\hat z$, so that its four-velocity has the components $u^0 = \gamma_N$,
$u_\parallel = -\gamma_N\beta_N\cos\theta$ and $u_T = \gamma_N\beta_N\sin\theta$ with respect to
$\hat n$. In the $\rho$ rest frame,
\begin{align}
	u^*_\parallel &= \gamma^*\left(u_\parallel - \beta^* u^0\right) = -\gamma^*\gamma_N\left(\beta_N\cos\theta + \beta^*\right),\\
	u^*_T &= u_T = \gamma_N\beta_N\sin\theta ,
\end{align}
and the angle between the laboratory axis, $-\vec u^{\,*}$, and $\hat n$ is
\begin{align}
	\tan\omega = \frac{u^*_T}{-u^*_\parallel}
	= \frac{\beta_N\sin\theta}{\gamma^*\left(\beta_N\cos\theta + \beta^*\right)} .
    \label{eq:omega_general}
\end{align}
In the limit $\beta_N\to 1$, this reduces to $\cos\omega = (\cos\theta + \beta^*)/(1 + \beta^*\cos\theta)$. For forward
emission, $\omega\approx 0$ and the laboratory distribution reproduces the helicity-frame one; for
backward emission, $\omega$ passes through $90^\circ$ near $\cos\theta = -\beta^*$, where a longitudinal
$\rho$ appears transverse (Figure~\ref{fig:omega_schematic_LNC}). Since the longitudinal $\rho$ is emitted
forward in LNV and backward in LNC events, LNV events keep the longitudinal shape in the laboratory, while
LNC events appear transversely polarised for $m_N\approx m_\tau$, where $\beta^*\approx 0.7$ as in
$\tau\to\rho\nu$ decays. For heavier HNLs the $\rho$ is faster, $\omega$ stays small over a larger range of
emission angles, and the LNC distribution approaches the longitudinal shape.  This picture treats the longitudinal and transverse $\rho$ states as incoherent; since both are produced coherently from the polarised HNL and the axis tilt lies in the decay plane, their interference also contributes to the laboratory distribution and enhances the effect, as included in the full calculation in \textsc{Sherpa}.
The laboratory-frame
correspondence to polarised $\tau$ decays used above therefore holds only for $m_N$ close to $m_\tau$; the
mass dependence is studied in Section~\ref{sec:rho_mass_dependence}.

\subsubsection{Energy fractions as laboratory observables}
\label{sec:energy_fractions}
For phenomenological studies, rather than rest-frame angles, we use the energy
fraction of a decay product $c$ with respect to its parent
$p$~\cite{bullock_tau_1993},
\begin{align}
	\mathcal{E}_{c} = \frac{E_{c}}{E_{p}},
	\label{eq:energy_fraction}
\end{align}
which is directly accessible in the laboratory frame. For a highly boosted
parent, the Lorentz boost along the direction of flight maps the rest-frame
angle linearly onto the energy fraction. 
For a two-body decay into a light
particle $c$ and a partner of mass $m$, one finds
\begin{align}
	\mathcal{E}_{c} \simeq \frac{1}{2}\,(1-r)\,(1+\cos\theta_c),
	\qquad r = \frac{m^2}{m_p^2},
	\label{eq:energy_fraction_angle_relation}
\end{align}
which reduces to $\cos\theta_c \simeq 2\,\mathcal{E}_{c} - 1$ for a light
partner. Thus $\mathcal{E}_c\to 1-r$ ($\to 0$) corresponds to forward
(backward) emission. Since this relation is linear, the Jacobian
$\mathrm{d}\cos\theta_c/\mathrm{d}\mathcal{E}_c$ is constant, and the
rest-frame distributions translate into energy-fraction distributions of the
same shape. For $N\to\mu\pi$, where $r$ is negligible,
Eq.~\eqref{eq:angular_distribution_pi} becomes
\begin{align}
	\frac{1}{\Gamma}\frac{\mathrm{d}\Gamma}{\mathrm{d}\mathcal{E}_{\mu}}
	\simeq 1 - P_N\left(2\,\mathcal{E}_{\mu} - 1\right),
	\label{eq:energy_distr_pi}
\end{align}
so that LNC (LNV) events favour hard (soft) muons. For $N\to\mu\rho$, the
$\rho$ mass restricts the muon energy fraction to
$0 \le \mathcal{E}_\mu \le 1 - r_\rho$, with $r_\rho = m_\rho^2/m_N^2$, and
Eq.~\eqref{eq:rho_angular_distr} becomes
\begin{align}
	\frac{1}{\Gamma}\frac{\mathrm{d}\Gamma}{\mathrm{d}\mathcal{E}_{\mu}}
	\simeq \frac{1}{1-r_\rho}\left[1 - b\,P_N\left(\frac{2\,\mathcal{E}_{\mu}}{1-r_\rho} - 1\right)\right].
	\label{eq:energy_distr_rho}
\end{align}

In the same way, the pion energy fraction within the $\rho$,
$\mathcal{E}_\pi = E_\pi/E_\rho \simeq (1+\cos\theta_\pi)/2$, translates
Eq.~\eqref{eq:rho_pion_angular_distr} into a symmetric energy sharing between
the two pions for transversely polarised $\rho$ mesons,
$\propto \mathcal{E}_\pi(1-\mathcal{E}_\pi)$, and an asymmetric one for
longitudinally polarised $\rho$ mesons, $\propto (2\,\mathcal{E}_\pi-1)^2$.

For three-body decays, the energy fraction of a single decay product is not
fixed by one emission angle, since the remaining momentum is shared between
the other two particles. Its distribution follows from integrating over the
momenta of the undetected neutrino and the third particle. For
$N\to e\nu_\mu\mu$, the energy fraction of the electron from the HNL vertex
follows, by Fierz symmetry, the same distribution as the charged lepton in
$\tau\to\ell\nu\nu$,
\begin{align}
	\frac{1}{\Gamma}\frac{\mathrm{d}\Gamma}{\mathrm{d}\mathcal{E}_{e}}
	&= \frac{1}{3}\,(1-\mathcal{E}_{e})\Big(5 + 5\mathcal{E}_{e} - 4\mathcal{E}_{e}^{2}\nonumber\\
	&\quad + P_N\,(1 + \mathcal{E}_{e} - 8\mathcal{E}_{e}^{2})\Big).
	\label{eq:leptonic_energy_distr}
\end{align}

We therefore use the energy fractions as observable for all decay channels in the validation presented in Section~\ref{sec:results}. They provide a common description of two- and three-body decays, for which no single rest-frame angle can be defined, and that can be applied in the same way at each step of the decay chain, such as $N\to\mu\rho$ followed by $\rho^\pm\to\pi^\pm\pi^0$, or the decay of $\tau$ leptons produced in HNL decays. Since they are defined in the laboratory frame, no boost into the rest frame of the decaying particle is needed. Moreover, for a highly boosted parent they are linearly related to the rest-frame emission angle, so their shapes have full sensitivity to the HNL helicity. Comparison of the energy fraction distributions of \Sherpa{} and \MGPP{} for LNC and LNV events can help directly test the modelling of the polarisation and spin-correlation effects described above.

%% file: sections/methods/methods.tex
The HNL is described by the \texttt{SM\_HeavyN\_Meson\_NLO} UFO~\cite{degrande_ufo_2012} model~\cite{degrande_fully-automated_2016,alva_heavy_2015}, which was also used in the ATLAS Run~2 search for HNLs~\cite{aad_search_2025}, and is loaded through the UFO interface of \Sherpa{}~\cite{hoche_beyond_2015}. We follow the common phenomenological approach of considering a single HNL $N$ with mass $m_N$ and mixing parameters $V_{\alpha N}$, treated as free parameters~\cite{atre_search_2009,drewes_phenomenology_2013,abdullahi_present_2023}. The masses of the other two HNLs in the model are set high enough that they decouple from the processes considered here. This approach does not capture interference effects between several quasi-degenerate HNLs, as discussed e.g.\ in Ref.~\cite{tastet_reinterpreting_2021}.
Since the HNL width is tiny compared with its mass, $\Gamma_N/m_N \lesssim 10^{-11}$ for the parameters considered here, production and decay are factorised in the narrow-width approximation~\cite{uhlemann_narrow-width_2009}: The HNL is treated as an on-shell particle in the production, and the cross section factorises into the production cross section and the decay branching ratio, with corrections of order $\Gamma_N/m_N$. Spin correlations between production and decay, which are lost in a naive factorisation, are retained by the spin-correlation algorithm of \Sherpa{}~\cite{richardson_spin_2001,laubrich_implementation_2006}, which connects the helicity amplitudes of production and decay through spin density matrices. Further details of the implementation are given in Ref.~\cite{baehr_simulation_2026}.

\subsection{HNL production in \Comix{}}
\label{sec:production_in_comix}
The production process is computed with the tree-level matrix-element generator \Comix{}~\cite{gleisberg_comix_2008}, which uses colour-dressed Berends--Giele recursion~\cite{berends_recursive_1988,duhr_color-dressed_2006}. Amplitudes are evaluated for all helicities, so that the helicity information is available for correlations with the decay.

\Comix{} supports Majorana fermions~\cite{hoche_beyond_2015}. For Majorana fermions, the direction of a fermion line is not fixed by a conserved fermion number. Following Ref.~\cite{denner_feynman_1992}, an orientation, the \emph{fermion flow}, is chosen along each fermion line, and spinors and vertex factors are assigned relative to it. In \Comix{}, the fermion flow through an external HNL is set by the parameter \texttt{WF_MODE}, which treats the HNL as a particle ($0$, default) or as an antiparticle ($1$). The same choice must be used in production and decay. \Comix{} could also compute the HNL decay, but it supports neither displaced decay vertices nor semileptonic decays into mesons. The decay is therefore handled by a separate \Sherpa{} module as described in the following.

\subsection{HNL decay in \Hadrons{}}
\label{sec:decay_in_hadrons++}
The \Hadrons{} module~\cite{siegert_simulation_2007,laubrich_implementation_2006} simulates the decays of hadrons and $\tau$ leptons, including hadronic currents. Adding the HNL to the list \texttt{UFO_HADRONS} in the run card lets \Hadrons{} decay it in the same way as a $\tau$ lepton, whose leptonic and semileptonic decays via a virtual $W$ boson have the same current structure. \Hadrons{} accounts for the finite lifetime of the decaying particle by placing the decay vertex at a distance from the production vertex sampled according to the proper lifetime and the boost of the particle.

For HNL masses well below $m_W$, the momentum dependence of the $W$ and $Z$ propagators can be integrated out, and the decay matrix element takes the current-current form
\begin{align}
	\mathcal{M} = K_{W/Z}\, L^{\mu}_{N\beta}\, J_{\mu},
	\qquad K_W = \frac{G_F}{\sqrt{2}}, \quad K_Z = \sqrt{2}\,G_F ,
	\label{eq:matrix_element_weak_with_factors}
\end{align}
where $L_{N\beta}$ is the current from the HNL to the displaced lepton of flavour $\beta$, and $J$ is a leptonic current $L$ or a hadronic current $H$ for leptonic or semileptonic decays, respectively. The gauge couplings and propagator factors are absorbed into $K_{W/Z}$; the mixing $V_{\beta N}$ only affects the overall normalisation, which is not used in this study, since the HNL width is set explicitly (Section~\ref{sec:setup}).

\subsubsection{Hadronic currents}
\label{sec:hadron_currents}
For HNL masses of a few GeV, the hadronic final state cannot be described in terms of free quarks. Instead, the hadronic current
\begin{align}
	H_{\mu} = V_{ud}\,\langle h_1\dots h_n|\,V_{\mu}-A_{\mu}\,|0\rangle
	\label{eq:hadron_current_gen}
\end{align}
is expressed through the momenta of the final-state hadrons $h_i$ and form factors that depend on the specific final state. All allowed hadronic decay final states can be simulated with non-perturbative form factor models extrapolated from $\tau$ decays, which is a good approximation for HNLs in a similar mass range. In the following we will exemplify the capabilities by studying the two decay channels with the highest branching ratios. Since the strong interaction conserves parity, a single pseudoscalar meson is produced only by the axial-vector current $A_\mu$, and a pair of pseudoscalar mesons only by the vector current $V_\mu$.

For $N\to\mu\pi$, the current is fixed by the pion decay constant,
\begin{align}
	H^{\mu} = V_{ud}\,\langle\pi^\pm|A^{\mu}|0\rangle = i\,V_{ud}\,f_{\pi}\,p_\pi^{\mu},
	\label{eq:hadron_current_one_hadron}
\end{align}
with $f_\pi = \SI{130.7}{MeV}$ and $V_{ud}=0.97377$ (\Sherpa{} current \texttt{VA_0_P}). Since the momentum transfer is fixed to $q^2=m_\pi^2$, no further form factor is needed.

The decay $N\to\mu\pi^\pm\pi^0$ is dominated by the $\rho$ resonance. At $\pi\pi$ invariant masses around $m_\rho$, chiral perturbation theory~\cite{weinberg_phenomenological_1979,gasser_chiral_1985}, which is an expansion in momenta well below the resonance region, does not apply, and the resonance has to be included explicitly in the form factor. The current is
\begin{align}
	H^{\mu} &= V_{ud}\,\langle\pi^\pm\pi^0|V^{\mu}|0\rangle \nonumber\\
	&= V_{ud}\,F_V(q^2)\,\left(p_{\pi^0}-p_{\pi^\pm}\right)^{\mu},
	\label{eq:hadron_current_two_hadrons}
\end{align}
with $q=p_{\pi^\pm}+p_{\pi^0}$ (\Sherpa{} current \texttt{VA_0_PP}). The vector form factor $F_V$ is taken either from the Kühn-Santamaria model (KSM)~\cite{kuhn__1990}, the default, which describes the $\rho(770)$ and its excitations $\rho(1450)$ and $\rho(1700)$ as Breit-Wigner resonances with energy-dependent widths, or from resonance chiral theory (R$\chi$T)~\cite{ecker_role_1989}, which extends chiral perturbation theory by the explicit resonance field for the $\rho(770)$ meson. In both cases, the $\rho$ mesons do not appear as an intermediate particle in the event; the two pions are generated directly with the full resonance structure.

\subsubsection{Leptonic currents}
\label{sec:leptonic_currents}
Leptonic currents describe both the HNL vertex and, in purely leptonic decays, the second leptonic vertex. In \Hadrons{} they are implemented as \texttt{VA_F_F} currents for a transition between two fermions $x$ and $y$~\cite{siegert_simulation_2007},
\begin{align}
	L_{\mu}(p_x,p_y,\lambda_x,\lambda_y)
	&= \anti{r}_x(p_x,\lambda_x)\nonumber\\
	&\quad\times\left[c_V\gamma_{\mu} + c_A\gamma_{\mu}\gamma_5\right] r_y(p_y,\lambda_y),
	\label{eq:leptonic_current_reg}
\end{align}
where $r$ denotes a $u$ or $v$ spinor and the couplings $c_V$, $c_A$ are set in the run card. The spinors are constructed as in Ref.~\cite{gleisberg_helicity_2003}, $u,v(p,\lambda) = (\slashed{p}\pm m)\,w(k_0,-\lambda)/\sqrt{2\,p\cdot k_0}$, with the same auxiliary vectors as in \Comix{}, so that the helicity amplitudes of production and decay can be correlated. The amplitudes for all helicity combinations are stored and passed to the spin-correlation algorithm~\cite{richardson_spin_2001,laubrich_implementation_2006}.
For Dirac fermions, \Sherpa{} chooses $u$ or $v$ from the particle/antiparticle property, and the SM couplings are used: $c_{WV}=1$, $c_{WA}=-1$ for the $W$ boson, and $c_{ZV}=I_3-2Q\sin^2\theta_W$, $c_{ZA}=-I_3$ for the $Z$ boson, where $I_3$ and $Q$ are the third component of the weak isospin and the electric charge of the fermion.

\subsection{Majorana fermion flow between production and decay}
   \label{sec:matrix_elements_of_majorana_particles}
For processes involving the Majorana HNL, the SM Feynman rules cannot be applied directly. In an LNV process such as $W^+\to\mu^+N\to\mu^+\mu^+\pi^-$, the fermion line through the HNL connects two antileptons, so that no direction of fermion-number flow can be assigned consistently along it. We therefore use the Feynman rules for Majorana fermions explained in Ref.~\cite{denner_feynman_1992}: a continuous fermion flow is chosen along each fermion line, and spinors, propagators and vertices are assigned according to the relative orientation of fermion flow and momentum. These rules introduce no new couplings; the $W$ boson still couples only to left-chiral fields. The two possible choices of the fermion-flow direction lead to amplitudes that differ at most by an overall sign, which drops out of the squared matrix element~\cite{denner_feynman_1992}.

At a vertex where the chosen fermion flow runs against the fermion-number flow of the attached Dirac fermion, the vertex $\mathcal{V}=\gamma^\mu(c_V+c_A\gamma^5)$ of Eq.~\eqref{eq:leptonic_current_reg} is replaced by its charge-conjugated form~\cite{denner_feynman_1992}. Using $C(\gamma^\mu)^TC^{-1}=-\gamma^\mu$ and $C(\gamma^\mu\gamma^5)^TC^{-1}=\gamma^\mu\gamma^5$, one finds
\begin{align}
	\mathcal{V}' = C\,\mathcal{V}^T C^{-1} = \gamma^\mu(-c_V + c_A\gamma^5) ,
\end{align}
so that a $V-A$ vertex becomes a $V+A$ vertex,
\begin{align}
	\mathcal{V}_{W} &= \gamma^\mu\left(1-\gamma^5\right) &&\Rightarrow\; \mathcal{V}'_{W} = -\gamma^\mu\left(1+\gamma^5\right),\nonumber\\
	\mathcal{V}_{Z} &= \tfrac{1}{2}\gamma^\mu\left(1-\gamma^5\right) &&\Rightarrow\; \mathcal{V}'_{Z} = -\tfrac{1}{2}\gamma^\mu\left(1+\gamma^5\right),
	\label{eq:vertex_factors_majorana_WZ}
\end{align}
where the $Z$ couplings are those of a neutrino line ($Q=0$, $I_3=+\tfrac12$) and all prefactors are absorbed into $K_{W/Z}$. The HNL thus couples through its right-chiral, charge-conjugate component, which is the origin of the opposite helicity of the decaying HNL in LNV events (Section~\ref{sec:helicity_effects}). Applying these rules to the full production-and-decay amplitudes and factorising them yields the production and decay matrix elements in Table~\ref{tab:factorisation_ME_majorana}.

In \Hadrons{}, these matrix elements are realised with the standard leptonic current \texttt{VA_F_F} of Eq.~\eqref{eq:leptonic_current_reg}. For each decay channel, the couplings $c_V$ and $c_A$ are set in the run card according to whether the HNL vertex is of $V-A$ or $V+A$ type (Table~\ref{tab:factorisation_ME_majorana}), i.e.\ $c_A=-1$ for $N\to\ell^-X$ and $c_A=+1$ for the charge-conjugate channel $N\to\ell^+\bar{X}$, while the HNL is treated as a particle in both production and decay (\texttt{WF_MODE}$\,=0$). The Majorana nature of the HNL enters entirely through the vertex couplings and the consistent fermion flow in production and decay.

\begin{table*}[!tbp]
	\centering
	\renewcommand{\arraystretch}{1.5}
	\begin{tabular}{cll|cc}
		 & Production & Decay & $\mathcal{M}_{\text{prod}}$ & $\mathcal{M}_{\text{dec}}$ \\
		\hline
		\multirow{2}{*}{LNC}
		& $W^-\to\ell_1^-N$ & $N\to\ell_2^+W^{-*}$ & $-\bar{u}(p_N)\,\gamma^{\mu}P_R\,v(p_1)$ & $-\bar{u}(p_2)\,\gamma^{\mu}P_R\,u(p_N)$ \\
		& $W^+\to\ell_1^+N$ & $N\to\ell_2^-W^{+*}$ & $\bar{u}(p_N)\,\gamma^{\mu}P_L\,v(p_1)$ & $\bar{u}(p_2)\,\gamma^{\mu}P_L\,u(p_N)$ \\
		\hline
		\multirow{2}{*}{LNV}
		& $W^-\to\ell_1^-N$ & $N\to\ell_2^-W^{+*}$ & $-\bar{u}(p_N)\,\gamma^{\mu}P_R\,v(p_1)$ & $\bar{u}(p_2)\,\gamma^{\mu}P_L\,u(p_N)$ \\
		& $W^+\to\ell_1^+N$ & $N\to\ell_2^+W^{-*}$ & $\bar{u}(p_N)\,\gamma^{\mu}P_L\,v(p_1)$ & $-\bar{u}(p_2)\,\gamma^{\mu}P_R\,u(p_N)$ \\
	\end{tabular}
	\caption{Factorised production and decay matrix elements at the HNL vertices for \texttt{WF_MODE}$=0$, where $\ell_1$ ($p_1$) is the prompt and $\ell_2$ ($p_2$) the displaced lepton, and $P_{L,R}=(1\mp\gamma^5)/2$. Couplings and propagator factors are absorbed into $K_{W/Z}$; for a $Z$-mediated decay an additional factor $\tfrac{1}{2}$ applies.}
	\label{tab:factorisation_ME_majorana}
\end{table*}

\FloatBarrier
\section{Simulation setup}
\label{sec:setup}
\label{sec:madgraph_and_pythia}
\label{sec:analysis}
We consider a benchmark HNL with mass $m_N=\SI{2}{GeV}$ and proper decay length $c\tau=\SI{10}{mm}$, produced in $pp$ collisions at $\sqrt{s}=\SI{13}{TeV}$. Both generators use the \texttt{SM_HeavyN_Meson_NLO} UFO model~\cite{degrande_fully-automated_2016,alva_heavy_2015,heavyn_meson}, which extends the \texttt{SM_HeavyN} model by a low-energy effective theory for the couplings of HNLs to mesons. 
In \MGaMC{}, this model is used for both
the production and the decay of the HNL. In \Sherpa{}, it is used only for
the production, computed with \Comix{}, while the HNL decay is handled by the
\Hadrons{} module with the dedicated decay matrix elements described in
Section~\ref{sec:decay_in_hadrons++}. This provides the displaced decay vertex and retains
the spin correlations between production and decay.
In both setups, the HNL width is set externally to $\Gamma_N = \SI{1.97e-14}{GeV}$, corresponding to $c\tau=\SI{10}{mm}$, since the automatic width calculation with this model double counts partonic and mesonic decay modes~\cite{heavyn_meson}. Each sample contains a single decay channel. Since all distributions are normalised to unit area, the mixing parameters $V_{\alpha N}$ only enter the overall normalisation.

The \Sherpa{}~3.0.4 samples are generated as described in Section~\ref{sec:implementation}, with the NNPDF3.0 NLO ($\alpha_s=0.118$) parton distributions and the default \Sherpa{} parton shower and hadronisation. To describe additional hard QCD radiation, the production process can be merged with matrix elements including additional jets using the multi-jet merging method of~\cite{hoche_qcd_2009}.
Two sets of samples are produced for the results shown in this work: one with the LO production process only, and one in which the production is merged with the one-jet matrix element using a merging scale of $Q_\text{cut}=\SI{20}{GeV}$. Each sample contains $10^5$ events.

The reference samples are generated with \MGaMC{}~\cite{alwall_automated_2014} 3.5.7, using the \texttt{NNPDF30NLO} parton distributions~\cite{the_nnpdf_collaboration_parton_2015}, and \Pythia{}~8~\cite{sjostrand_introduction_2015} for parton showering and hadronisation. For all three channels, production and decay are generated together as a single process at LO, $pp\to W^{\pm}\to N\mu^{\pm}$ with $N$ decaying in the same decay chain, and no \textsc{MadSpin} step is used. A computation at NLO was not pursued, since the phase-space integration did not converge reliably for these final states. The spin correlations between production and decay are retained by the decay chain.

In \MGaMC{}, mesons can only appear as external final-state particles of the
matrix element. They are treated as stable particles with a fixed mass, so
neither their finite width nor their subsequent decay, including the spin
correlations with the production process, can be described within the
generator. This is a general limitation of the matrix-element approach for
hadronic HNL decays, and it is one of the main motivations for the \Sherpa{}
implementation presented here.
For the comparison, we approximated the finite $\rho$ width in the \MGPP{}
samples with an ad hoc procedure of our own, applied after event generation.
In the HNL rest frame, i.e.\ the $\rho\mu$ rest frame, the $\rho$ virtuality
$\sqrt{Q^2}$ is resampled from a Breit-Wigner distribution with
$\Gamma_\rho = \SI{0.149}{GeV}$, restricted to
$\SI{0.3}{GeV} < \sqrt{Q^2} < \SI{1.5}{GeV}$. The $\rho$ and $\mu$ momenta are
then recomputed along their original directions such that energy and momentum
are conserved, leaving the HNL momentum unchanged. The $\rho$ is subsequently
decayed isotropically by \Pythia{}~8, so no information on its polarisation
is retained. Since this procedure contains no momentum-dependent form factors,
the resulting $\rho$ line shape in the \MGPP{} samples is only an approximation (see Sec.~\ref{sec:semileptonic_decay_rho}).
All samples are analysed at hadron level from their HepMC event records with a common stand-alone Python analysis, so that identical definitions and selections are applied to both generators.

\begin{figure*}[!tbp]
  \centering
  \oversbl[0.4]{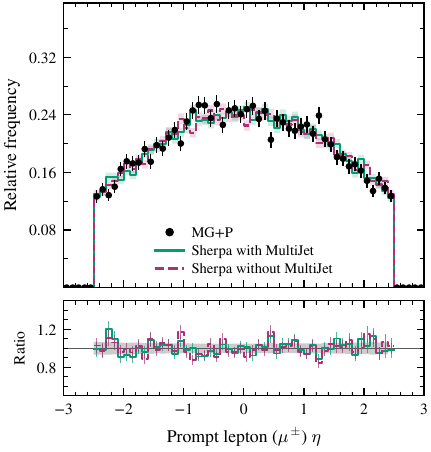}{fig:eta_prompt_lepton}{15}{185}
  \oversbl[0.4]{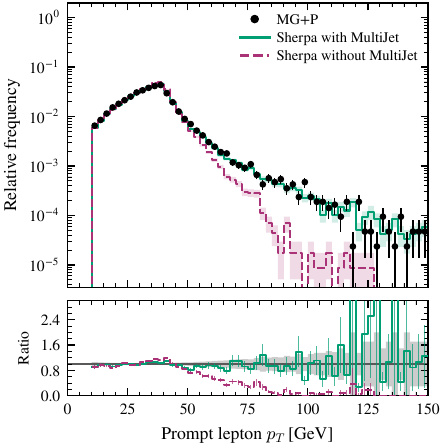}{fig:p_T_prompt_lepton}{15}{185}
  \caption{\suba Pseudorapidity and \subb transverse momentum of the prompt muon for the $N\to\mu\pi$ samples, for \MGPP{} and for \Sherpa{} with and without multijet merging.}
  \label{fig:kin_promptl_and_HNL}
\end{figure*}

%% file: sections/results/results.tex
\begin{figure*}[!tbp]
  \centering
  \oversbl[0.4]{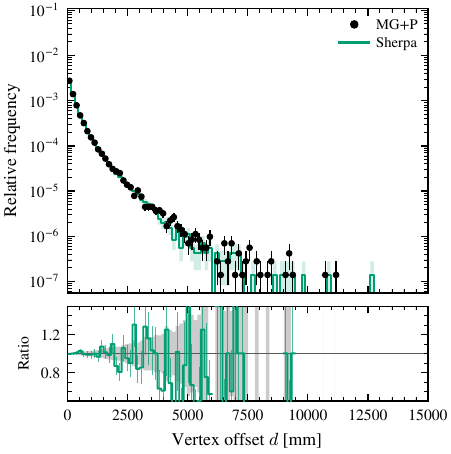}{fig:Vertex_diff_lab}{15}{185}
  \oversbl[0.4]{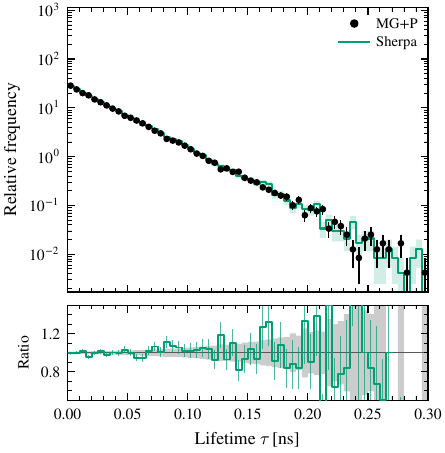}{fig:Time_diff_rest_in_ns}{15}{185}
  \caption{\suba Decay length of the HNL in the laboratory frame and \subb proper decay time, for the $N\to\mu\pi$ samples.}
  \label{fig:vertex_and_time_offset}
\end{figure*}

In this section, the \Sherpa{} implementation is validated against the \MGPP{} reference samples described in Section~\ref{sec:setup}. We first compare the production kinematics and the general decay properties of the HNL, and then the leptonic and semileptonic decay channels in turn. All distributions are normalised to unit area, the error bars indicate the statistical uncertainties, and the lower panels show the ratio to \MGPP{}. Since LNC and LNV events correspond to opposite helicities of the decaying HNL, as discussed in Section~\ref{sec:helicity_effects}, their decay distributions differ, and all decay observables are therefore shown separately for the two event classes. The production kinematics are independent of this distinction and are shown inclusively.

\subsection{HNL production}
\begin{table*}[!tbp]
  \centering
  \renewcommand{\arraystretch}{1.25}
  \begin{tabular}{l c | l c}
    \hline
    Decay channel & $\Gamma$ [GeV] & Charge-conjugate channel & $\Gamma$ [GeV] \\
    \hline
    $N \to e^{-}\,\nu_{\mu}\,\mu^{+}$    & $7.161\times 10^{-13}$ & $N \to e^{+}\,\bar{\nu}_{\mu}\,\mu^{-}$    & $7.154\times 10^{-13}$ \\
    $N \to \mu^{-}\,\nu_{\mu}\,\mu^{+}$  & $6.994\times 10^{-13}$ & $N \to \mu^{+}\,\bar{\nu}_{\mu}\,\mu^{-}$  & $6.996\times 10^{-13}$ \\
    $N \to \tau^{-}\,\nu_{\mu}\,\mu^{+}$ & $4.550\times 10^{-17}$ & $N \to \tau^{+}\,\bar{\nu}_{\mu}\,\mu^{-}$ & $4.548\times 10^{-17}$ \\
    \hline
    $N \to \pi^{+}\,\mu^{-}$  & $3.444\times 10^{-13}$ & $N \to \pi^{-}\,\mu^{+}$  & $3.444\times 10^{-13}$ \\
    $N \to \rho^{+}\,\mu^{-}$ & $7.552\times 10^{-13}$ & $N \to \rho^{-}\,\mu^{+}$ & $7.550\times 10^{-13}$ \\
    \hline
  \end{tabular}
  \caption{Partial decay widths of the simulated HNL decay channels computed by \Sherpa{}.}
  \label{tab:decay_widths}
\end{table*}

\label{sec:production_results}

Figure~\ref{fig:kin_promptl_and_HNL} shows the pseudorapidity and transverse momentum of the prompt muon for the $N\to\mu\pi$ samples. Since the production does not depend on the decay channel, the other samples behave identically, and since the prompt muon and the HNL are produced back-to-back in the $W$ rest frame, the HNL distributions show the same features. The $\eta$ distributions are symmetric and agree well between the generators, as do those of all other particles in the event, which are therefore not shown in the following.

The $p_T$ spectra agree in the peak region but differ in the high-$p_T$ tails, which are sensitive to the description of additional QCD radiation. Without multijet merging, both the LO \MGPP{} and the \Sherpa{} predictions rely on the parton shower alone in this region, and the differences between them reflect the different shower models. Multijet merging~\cite{catani_qcd_2001,hoche_qcd_2009} describes the recoil against a hard jet with the exact one-jet matrix element and therefore yields harder tails than either shower-only prediction. As this provides the more reliable description of the high-$p_T$ region, the merged \Sherpa{} samples are used throughout the remainder of this section.
\FloatBarrier
\subsection{HNL decay properties}
\begin{figure*}[!tbp]
  \centering
  \oversbl[0.4]{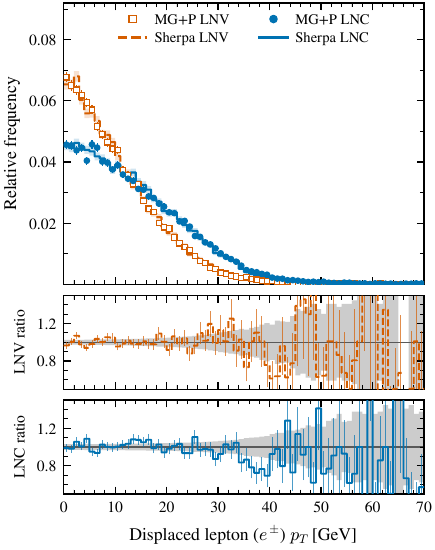}{fig:p_T_leptmuel_first_displaced_lepton_comp}{12}{240}
  \oversbl[0.4]{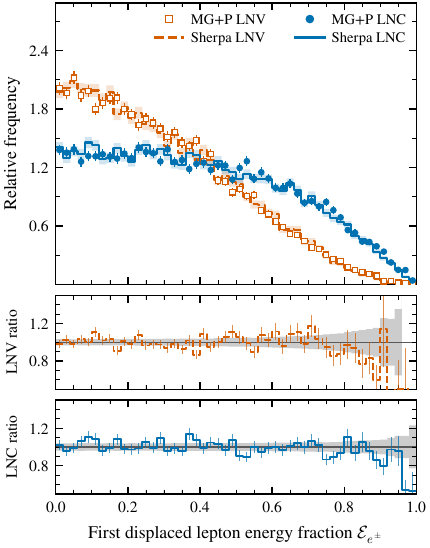}{fig:spin_corr_lept_x}{12}{240}
  \caption{\suba Transverse momentum and \subb energy fraction $\mathcal{E}_e=E_e/E_N$ of the electron from the HNL vertex in $N\to e^{\mp}\nu_\mu\mu^{\pm}$, for LNC and LNV events.}
  \label{fig:p_T_leptonic_muel}
\end{figure*}

Table~\ref{tab:decay_widths} lists the partial decay widths computed by \Sherpa{}. Charge-conjugate channels agree at the per-mille level, as expected in the absence of CP violation. The table also includes the decay into a $\tau$ lepton. This channel is also available in \MGPP{}, where the $\tau$ is decayed by \Pythia{} without the spin information of the HNL decay; in \Sherpa{}, the $\tau$ is decayed by \Hadrons{} with the spin correlations retained.
\label{sec:general_decay_results}

Figure~\ref{fig:vertex_and_time_offset} shows the decay length of the HNL in the laboratory frame and its proper decay time for the $N\to\mu\pi$ samples. The proper decay time follows an exponential distribution with the mean $\tau$ corresponding to $c\tau=\SI{10}{mm}$, as set in both generators. The laboratory decay length, $d=\beta\gamma c\,t$, additionally depends on the boost of each HNL and therefore does not follow a single exponential. Both distributions agree well between the generators.
\FloatBarrier
\subsection{Leptonic decays}
\begin{figure*}[!tbp]
  \centering
  \oversbl[0.4]{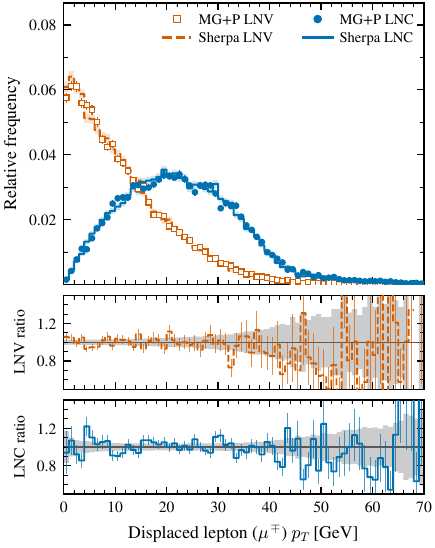}{fig:p_T_first_displaced_lepton_comp_piplus}{12}{240}
  \oversbl[0.4]{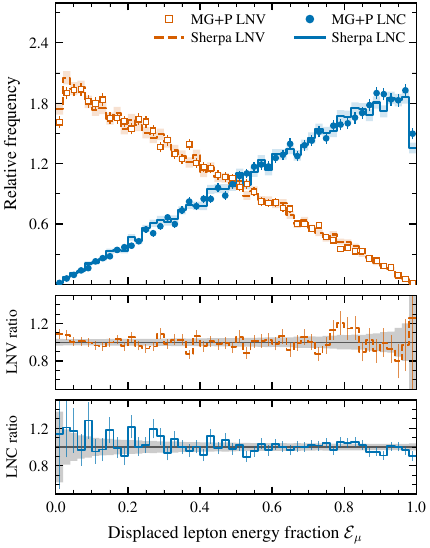}{fig:p_T_semileptonic_pi_energy_distr}{12}{240}
  \caption{\suba Transverse momentum and \subb energy fraction $\mathcal{E}_\mu=E_\mu/E_N$ of the displaced muon in $N\to\mu^{\mp}\pi^{\pm}$, for LNC and LNV events.}
  \label{fig:p_T_semilept_pi}
\end{figure*}

\begin{figure*}[!tbp]
  \centering
  \oversbl[0.4]{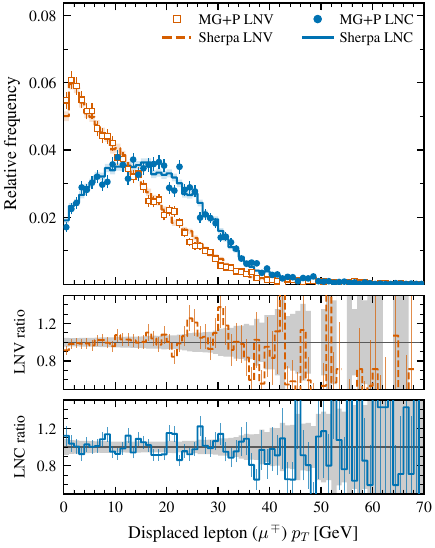}{fig:p_T_first_displaced_lepton_comp_rho}{12}{240}
  \oversbl[0.4]{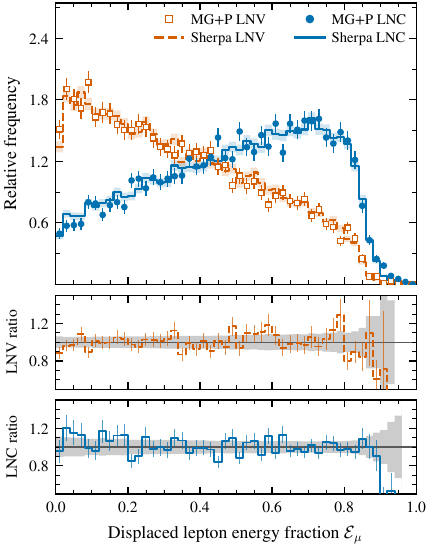}{fig:semileptonic_rho_energy_distr_lept}{12}{240}
  \caption{\suba Transverse momentum and \subb energy fraction $\mathcal{E}_\mu=E_\mu/E_N$ of the displaced muon in $N\to\mu^{\mp}\rho^{\pm}$, for LNC and LNV events. The \Sherpa{} samples use the KSM form factor.}
  \label{fig:p_T_semilept_rho}
\end{figure*}

\label{sec:leptonic_decay_results}

Since its charged leptons have different flavours, the decay $N\to e^{\mp}\nu_\mu\mu^{\pm}$ proceeds only via a $W$ boson and thus tests the $W$-mediated leptonic decay without $Z$ contributions. The electron originates from the HNL vertex and the $\mu\nu_\mu$ pair from the $W^*$ decay. Figure~\ref{fig:p_T_leptonic_muel}a shows the transverse momentum of the electron: LNC and LNV events differ because of the opposite HNL helicities, and \Sherpa{} reproduces \MGPP{} well in both event classes. The same holds for the muon and the neutrino from the $W^*$ decay, which are not shown.

The effect of the HNL polarisation is directly visible in the energy fraction of the electron, $\mathcal{E}_e = E_e/E_N$, shown in Figure~\ref{fig:spin_corr_lept_x}. In LNV events, the same-sign prompt and displaced leptons are preferentially emitted in the same direction, and in LNC events, the opposite-sign leptons in opposite directions. Both generators reproduce the expected distribution of Eq.~\eqref{eq:leptonic_energy_distr}.
\FloatBarrier
\subsection{Semileptonic decays}
\begin{figure*}[!tbp]
  \centering
  \oversbl[0.4]{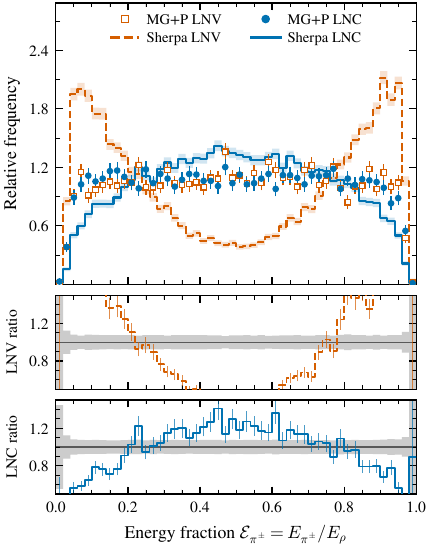}{fig:semileptonic_rho_energy_distr_pi}{12}{240}
  \oversbl[0.4]{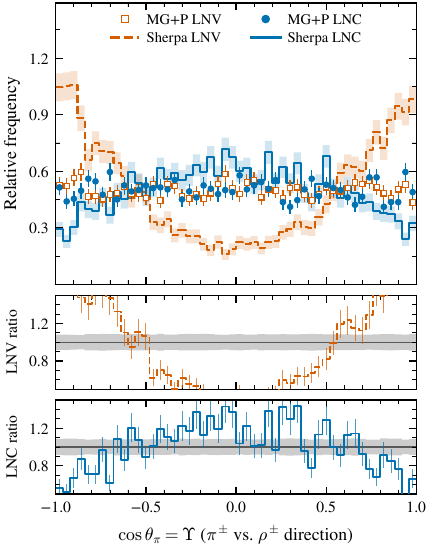}{fig:spin_corr_semilept}{12}{180}
  \caption{Spin correlations in $\rho^\pm\to\pi^\pm\pi^0$: \suba energy fraction $\mathcal{E}_{\pi^\pm}=E_{\pi^\pm}/E_\rho$ of the charged pion and \subb the observable $\Upsilon$, for LNC and LNV events.}
  \label{fig:semileptonic_rho_energy_distr_lept_rho_rest}
\end{figure*}

\label{sec:semileptonic_decay_results}

\paragraph{\boldmath$N\to\mu\pi$}

Figure~\ref{fig:p_T_semilept_pi}a shows the transverse momentum of the displaced muon. As in the leptonic channel, the distributions differ between LNC and LNV events because of the opposite HNL helicities, and \Sherpa{} and \MGPP{} agree well in both event classes; the same holds for the pion, which is not shown.

In this two-body decay, the muon and the pion are emitted back-to-back in the HNL rest frame, so that $\mathcal{E}_\pi \simeq 1-\mathcal{E}_\mu$. The energy fraction of the muon, shown in Figure~\ref{fig:p_T_semileptonic_pi_energy_distr}, follows the expected behaviour of Eq.~\eqref{eq:angular_distribution_pi}: in LNC events, the muon is preferentially emitted along the HNL direction of flight ($\mathcal{E}_\mu\to 1$), and in LNV events opposite to it ($\mathcal{E}_\mu\to 0$). \Sherpa{} and \MGPP{} agree well.

\paragraph{\boldmath$N\to\mu\rho$}
\label{sec:semileptonic_decay_rho}

Figure~\ref{fig:p_T_semilept_rho}a shows the transverse momentum of the displaced muon, which exhibits the same LNC and LNV behaviour in \Sherpa{} and \MGPP{}; the same holds for the $\rho$ meson, which is not shown. The energy fraction of the muon, shown in Figure~\ref{fig:semileptonic_rho_energy_distr_lept}, follows the same pattern as in the pion channel, with the asymmetry reduced by the vector nature of the $\rho$ according to Eq.~\eqref{eq:rho_angular_distr}, and with the range of $\mathcal{E}_\mu$ reduced by the $\rho$ mass. Again, \Sherpa{} and \MGPP{} agree well.

\begin{figure}[!tbp]
  \centering
  \includegraphics[width=\columnwidth]{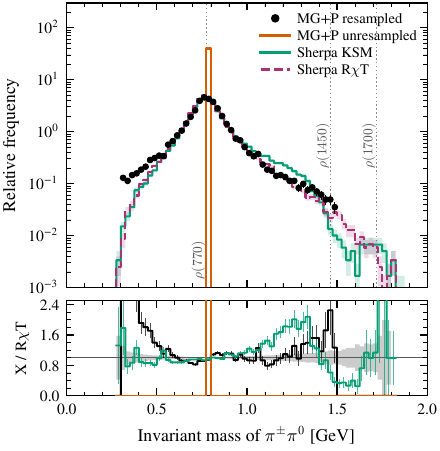}
  \caption{Invariant mass of the $\pi^\pm\pi^0$ system in $N\to\mu^{\mp}\pi^{\pm}\pi^0$ for \MGPP{} and for \Sherpa{} with the KSM and R$\chi$T form factors. The dashed lines indicate the masses of the $\rho(770)$, $\rho(1450)$ and $\rho(1700)$ resonances.}
  \label{fig:rho_invmass_madg_sherpa}
\end{figure}

Since \Sherpa{} generates the two pions directly, as described in Section~\ref{sec:hadron_currents}, the $\rho$ is reconstructed from its decay products in both generators. Figure~\ref{fig:rho_invmass_madg_sherpa} compares the resulting $\pi^\pm\pi^0$ invariant mass, shown as a ratio to the \Sherpa{} R$\chi$T prediction in the lower panel. Without the ad hoc resampling of Section~\ref{sec:setup}, all \MGPP{} events lie at the fixed $\rho$ mass of $\SI{775}{MeV}$, which shows directly that the width of the resampled \MGPP{} distribution is put in by hand and is not predicted by the generator. After resampling, the generators agree well at the $\rho(770)$ peak but differ in the tails: the resampled distribution populates the region below about $\SI{0.6}{GeV}$ more strongly than \Sherpa{} and ends abruptly at the resampling limit of $\SI{1.5}{GeV}$. Both \Sherpa{} form-factor models instead predict the full line shape from the hadronic current and populate higher masses. The KSM incorporates the effects of higher $\rho$ resonances, partially with negative coefficients in the default \Sherpa{} setting according to tunes to experimental $\tau$ decay data, and thus predicts a more reliable lineshape than the R$\chi$T model for invariant masses above $\SI{1}{GeV}$~\cite{laubrich_implementation_2006}.

The generators differ clearly in the subsequent decay $\rho^\pm\to\pi^\pm\pi^0$, shown in Figure~\ref{fig:semileptonic_rho_energy_distr_lept_rho_rest}. In \MGPP{}, the spin information of the $\rho$ is lost, and the pions are distributed as in the decay of an unpolarised $\rho$. In \Sherpa{}, the pions in LNC events tend to share the $\rho$ energy equally ($\mathcal{E}_\pi\approx 0.5$), i.e.\ they are emitted perpendicular to the $\rho$ direction of flight, whereas in LNV events one pion carries most of the energy i.e.\ the pions are emitted along the $\rho$ flight direction. With respect to the laboratory axis, this corresponds to transversely and longitudinally polarised $\rho$ mesons, respectively, as expected from Eq.~\eqref{eq:rho_pion_angular_distr} and the discussion in Section 2.3; in the helicity frame, both event classes have the same
longitudinal fraction, Eq.~\eqref{eq:fL_rho}. The same behaviour is seen in the distribution of
$\Upsilon$, Eq.~\eqref{eq:upsilon}, shown in Figure~\ref{fig:spin_corr_semilept}. These spin correlations
are reproduced by \Sherpa{} but not by \MGPP{}, where the $\rho$ decays isotropically.
Experimentally, $\Upsilon$ requires the $\pi^0$ momentum, which is not directly measured at a displaced vertex using tracking detectors. It can be reconstructed from the charged-lepton and charged-pion tracks, using the HNL flight direction and the $\rho$-mass constraint~\cite{bahmani_techniques_2025}. This reconstruction has a two-fold ambiguity, and $\Upsilon$ can be evaluated for both solutions. For a boosted $\rho$, $|\vec p_{\pi^\pm}+\vec p_{\pi^0}|\simeq E_{\pi^\pm}+E_{\pi^0}$, so that $\Upsilon$ is approximately proportional to the energy asymmetry $(E_{\pi^\pm}-E_{\pi^0})/(E_{\pi^\pm}+E_{\pi^0})$, up to the factor $m_{\pi\pi}/\sqrt{m_{\pi\pi}^2-4m_\pi^2}\approx 1.07$ at the $\rho$ peak. The $\rho$ polarisation thus gives access to the HNL helicity, and so to LNC versus LNV decays, independently of the displaced-lepton charge, although the separating power decreases with the HNL mass (Section~\ref{sec:rho_mass_dependence}).
\begin{table*}[!tbp]
  \centering
  \renewcommand{\arraystretch}{1.2}
  \begin{tabular}{c|c|c|cc|cc|c}
    \hline
    $m_N$ & $\beta^*$ & $f_L$ expected & \multicolumn{2}{c|}{$f_L$, helicity frame}
          & \multicolumn{2}{c|}{$f_L^{\rm eff}$, laboratory ($\Upsilon$)} & $\Delta f_L^{\rm eff}$ \\
    {[GeV]} & & Eq.~\eqref{eq:fL_rho} & LNC & LNV & LNC & LNV & LNV$-$LNC \\
 \hline
    2  & 0.74 & 0.77 & 0.76 & 0.76 & 0.17 & 0.75 & 0.58 \\
    3  & 0.88 & 0.88 & 0.87 & 0.87 & 0.33 & 0.87 & 0.54 \\
    5  & 0.95 & 0.95 & 0.95 & 0.95 & 0.59 & 0.94 & 0.35 \\
    10 & 0.99 & 0.99 & 0.99 & 0.99 & 0.85 & 0.98 & 0.13 \\
    \hline
  \end{tabular}
  \caption{Longitudinal fraction of the $\rho$ in $N\to\mu^\mp\rho^\pm$ for different HNL masses. The expected
  value is Eq.~\eqref{eq:fL_rho} with $m_\rho = \SI{0.775}{GeV}$; $\beta^*$ is the $\rho$ velocity in the HNL
  rest frame. The helicity-frame values are fitted with
  Eq.~\eqref{eq:rho_pion_angular_distr} in the HNL rest frame, the laboratory values with the same function to
  the distribution of $\Upsilon$, Eq.~\eqref{eq:upsilon}. The statistical uncertainties of the fitted values
  are at most 0.003. $\Delta f_L^{\rm eff}$ = LNV $-$ LNC quantifies the separation between LNC and LNV
  events in $\Upsilon$.}
  \label{tab:fL_vs_mass}
\end{table*}

\begin{figure*}[!tbp]
  \centering
   \includegraphics[width=1\textwidth]{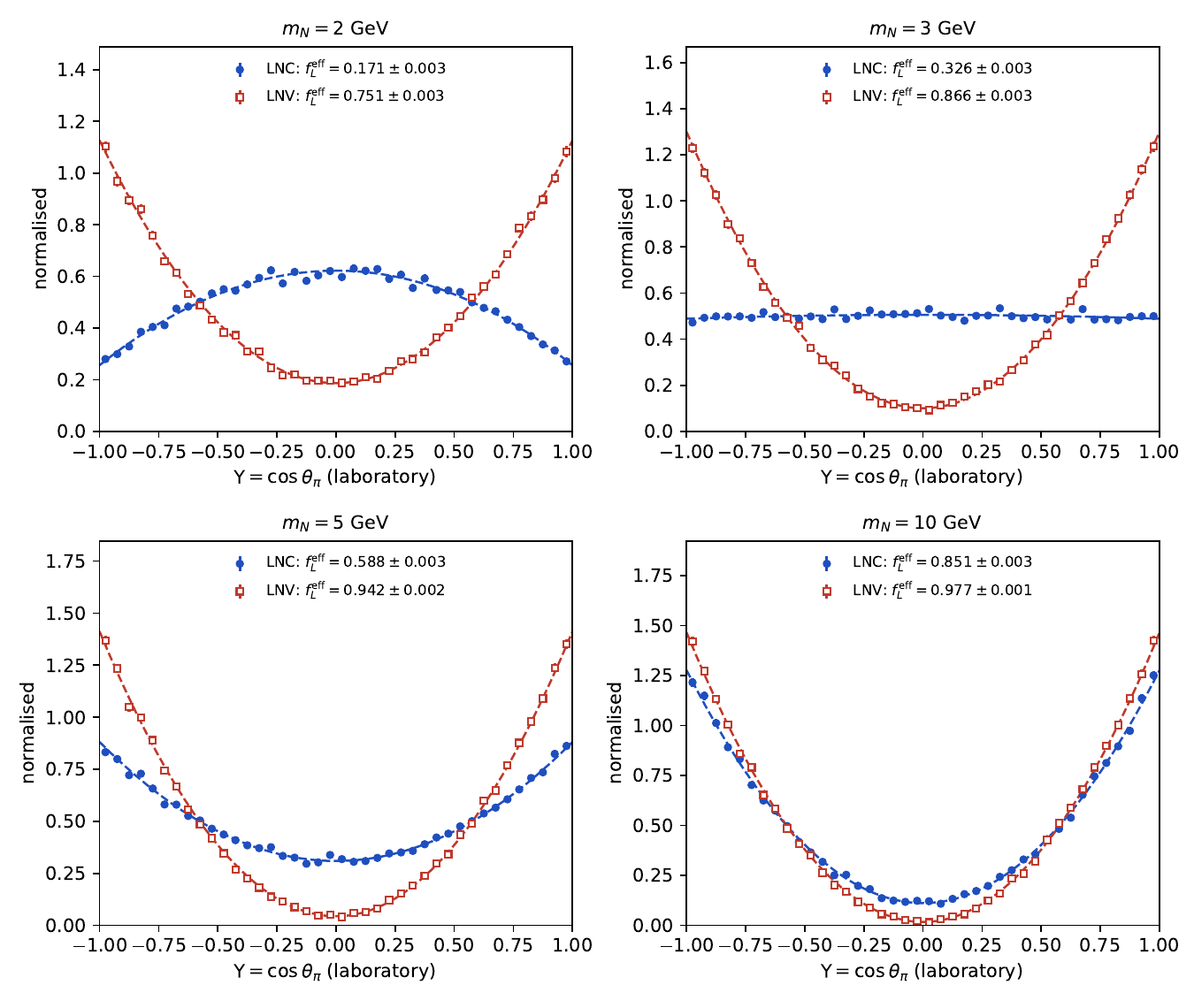}\hfill

  \caption{Normalised distributions of $\Upsilon$ for LNC and LNV events at $m_N = 2$, 3, 5 and \SI{10}{GeV},
  generated with \Sherpa{}. The lines show fits of Eq.~\eqref{eq:rho_pion_angular_distr}.}
  \label{fig:upsilon_vs_mass}
\end{figure*}

\subsection{Dependence of the \texorpdfstring{$\rho$}{rho} polarisation observables on the HNL mass}
\label{sec:rho_mass_dependence}
The study of the $N\to\mu\rho$ channel above was performed for $m_N = \SI{2}{GeV}$. This mass is close to the
$\tau$-lepton mass, and the LNC and LNV distributions of the energy-sharing observable $\Upsilon$ were therefore
expected to resemble those known from $\tau\to\rho\nu$ decays, where the energy sharing between the $\pi^\pm$ and
the $\pi^0$ is used to measure the $\rho$ helicity and hence the $\tau$
polarisation~\cite{rouge_tau_1991,Bahmani:2019thesis}. As discussed in Section~\ref{sec:helicity_effects}, this
analogy holds only for HNL masses close to $m_\tau$. To study the mass dependence, samples of
$W^\pm\to\mu^\pm N$, $N\to\mu^\mp\rho^\pm$ were generated with \Sherpa{} for $m_N = 2$, 3, 5 and \SI{10}{GeV},
with $c\tau_N = \SI{10}{mm}$ and $10^5$ events each, and analysed at generator level without kinematic selection.

The $\rho$ polarisation is extracted from one-parameter fits of Eq.~\eqref{eq:rho_pion_angular_distr} to the
normalised $\cos\theta_\pi$ distributions, with two choices of the axis:
\begin{itemize}
  \item the \emph{helicity frame}, where the axis is the $\rho$ direction in the HNL rest frame. This requires
    the HNL four-momentum and measures the $\rho$ polarisation at the decay vertex, Eq.~\eqref{eq:fL_rho};
  \item the \emph{laboratory frame}, where the axis is the $\rho$ direction in the laboratory. In this case
    $\cos\theta_\pi = \Upsilon$ is obtained from laboratory energies alone, Eq.~\eqref{eq:upsilon}, which makes it
    accessible without reconstructing the HNL rest frame.
\end{itemize}
In the laboratory frame the fitted value $f_L^{\rm eff}$ is an effective quantity that characterises the shape
of the distribution: $f_L^{\rm eff} = 1/3$ corresponds to a flat distribution.

The helicity-frame values in Table~\ref{tab:fL_vs_mass} agree with Eq.~\eqref{eq:fL_rho} for LNC and LNV events
alike, within 1.5\%; the small deficit is consistent with the finite $\rho$ width.
This confirms that the $\rho$ polarisation at the decay vertex is the same for LNC and LNV decays at all masses
studied. In the laboratory frame, LNV events keep the longitudinal shape at all masses, while the LNC
distribution changes from transverse-like at \SI{2}{GeV} ($f_L^{\rm eff} = 0.17$) to flat at \SI{3}{GeV}
($0.33$) and becomes increasingly longitudinal at higher masses ($0.59$ and $0.85$ at 5 and \SI{10}{GeV}) (Figure~\ref{fig:upsilon_vs_mass}), as expected from the emission-direction
argument of Section~\ref{sec:helicity_effects}. Consequently, the LNC/LNV separation in $\Upsilon$ decreases
with the HNL mass, from $\Delta f_L^{\rm eff} = 0.58$ at \SI{2}{GeV} to $0.13$ at \SI{10}{GeV}.

In these samples the decay $N\to\mu^\mp\rho^\pm$ is forced, so that each mass point contains the same number of
$\mu\rho$ events and we compare only their shapes directly. In nature, the branching ratio of this channel
decreases with the HNL mass. For equal mixing with the three lepton flavours, $N\to\mu^-\pi^+\pi^0$ reaches a
maximal branching ratio of about 10\% and falls below 1\% for $m_N$ above about
\SI{4.6}{GeV}~\cite{bondarenko_phenomenology_2018}. 
This reflects the opening of multi-hadron final states:
single-meson channels, including the $\rho$, saturate the hadronic width only up to $m_N\approx\SI{1.5}{GeV}$,
while between 2 and \SI{5}{GeV} multi-meson final states account for 50-80\% of the semileptonic
width~\cite{bondarenko_phenomenology_2018}.
These are also available within the \Sherpa{} simulation chain with dedicated form factor models and will be studied in a future work.

The $\tau$-like behaviour observed at $m_N = \SI{2}{GeV}$ is a consequence of the similar kinematics,
$f_L = 0.77$ and $\beta^* = 0.74$ compared with $f_L = 0.72$ and $\beta^* = 0.68$ for the $\tau$, and cannot be
transferred to heavier HNLs. Studies that use the energy sharing in $N\to\ell\rho$ to distinguish LNC from LNV
decays, and hence Dirac from Majorana HNLs~\cite{tastet_dirac_2020}, have to model the LNC and LNV distributions
separately for each HNL mass. This requires a generator that keeps the spin correlations through the full decay
chain, as \Sherpa{} does. With an isotropic $\rho$ decay, as in the \MGPP{} samples,
the $\Upsilon$ distributions are flat for both LNC and LNV decays, and the two can no
longer be distinguished. Note that the decay matrix element calculations are based on their corresponding $\tau$ decay channels. While this is a very good approximation around $m_N = \SI{2}{GeV}$, at significantly higher masses it might have to be improved with further studies, e.g.\ whether the $W$ propagator has to be included in Eq.~(\ref{eq:matrix_element_weak_with_factors}), whether the form factor models in Sec.~\ref{sec:hadron_currents} and their parameters are still valid, or whether further resonances have to be included.

\FloatBarrier